\documentclass[longauth]{aa}
\usepackage{graphicx}
\usepackage{txfonts}
\usepackage{xcolor}
\usepackage{courier}
\usepackage{gensymb}
\usepackage{booktabs}
\usepackage{orcidlink}
\usepackage{siunitx}
\usepackage[utf8]{inputenc}
\DeclareUnicodeCharacter{2212}{-}
\usepackage{multirow}
\usepackage{subcaption}
\usepackage{float}  
\usepackage{makecell}

\usepackage{hyperref}
\hypersetup{colorlinks,allcolors=blue}

\definecolor{applegreen}{rgb}{0.55, 0.71, 0.0}

\begin{document} 
\title{A multi-tracer view of the cold ISM: dust, CO, and [CI] in dusty star-forming galaxies at cosmic noon}

   \author{D. Ismail\inst{1}\orcidlink{0009-0007-2281-4944}
          \and 
          P. Cox\inst{2}
          \and
          R. Neri\inst{3}
          \and 
          E. Borsato\inst{4}
          \and 
          P. Prajapati\inst{5, 6}
          \and 
          H.~S.~B. Algera\inst{7}
          \and 
          A.~J Baker\inst{8, 9}
          \and 
          T.~J.~L.~C Bakx\inst{10}
          \and
          A. Beelen\inst{11}
          \and 
          G.~J. Bendo\inst{12}
          \and 
          S. Berta\inst{3}
          \and 
          K.~M. Butler\inst{10}
          \and 
          G. Gururajan\inst{13,14}
          \and 
          M. Krips\inst{3}
          \and 
          L. Marchetti\inst{15, 16}
          \and 
          A. Omont\inst{2}
          \and
          D.~A. Riechers\inst{5}
          \and 
          P. van der Werf\inst{17}
          \and 
          C. Vlahakis\inst{18}
          \and 
          A. Wei{\ss}\inst{6} 
          \and 
          C. Yang\inst{19}
          }

   \institute{Observatoire Astronomique de Strasbourg, Universit\'e de Strasbourg, CNRS, UMR 7550, 67000 Strasbourg, France \\ 
            \email{diana.ismail@astro.unistra.fr}  
    \and 
            Sorbonne Universit{\'e}, UPMC Universit{\'e} Paris 6 and CNRS, UMR 7095, Institut d'Astrophysique de Paris, 98bis boulevard Arago, 75014 Paris, France  
    \and 
            Institut de Radioastronomie Millim\'etrique (IRAM), 300 rue de la Piscine, 38400 Saint-Martin-d'H{\`e}res, France 
    \and 
            Dipartimento di Fisica e Astronomia “G. Galilei,” Universit`a di Padova, vicolo dell’Osservatorio 3, I-35122 Padova, Italy 
    \and 
            Institute for Astrophysics, University of Cologne, Z\"{u}lpicher Stra{\ss}e 77, 50937 Cologne, Germany 
    \and    
            Max Planck Institute for Radio Astronomy (MPIfR), Auf dem H\"{u}gel 69, 53121 Bonn, Germany 
    \and 
            Institute of Astronomy and Astrophysics, Academia Sinica, 11F of Astronomy-Mathematics Building, No.1, Sec. 4, Roosevelt Rd, Taipei 106319, Taiwan, R.O.C 
    \and 
            Department of Physics and Astronomy, Rutgers University—New Brunswick, NJ 08854-8019, USA 
    \and 
            Department of Physics and Astronomy, University of the Western Cape, Bellville 7535, Cape Town, South Africa 
    \and 
            Departement of Space, Earth \& Environment, Chalmers University of Technology, Chalmersplatsen 4, Gothenburg SE-412 96, Sweden 
    \and
            Aix-Marseille Université, CNRS and CNES, Laboratoire d’Astrophysique de Marseille, 38, rue Frédéric Joliot-Curie 13013 Marseille, France 
    \and 
            UK ALMA Regional Center Node, Jodrell Bank Center for Astrophysics, Department of Physics and Astronomy, The University of Manchester, Oxford Road, Manchester M13 9PL, United Kingdom 
    \and 
            Scuola Internazionale Superiore Studi Avanzati (SISSA), Physics Area, Via Bonomea 265, 34136 Trieste, Italy 
    \and 
            IFPU-Institute for Fundamental Physics of the Universe, Via Beirut 2, 34014 Trieste, Italy 
    \and 
            Department of Physics and Astronomy, University of the Western Cape, Private Bag X17, Bellville 7535, Cape Town, South Africa 
    \and  
            Istituto Nazionale di Astrofisica, Istituto di Radioastronomia, via Gobetti 101, 40129 Bologna, Italy 
    \and 
            Leiden University, Leiden Observatory, PO Box 9513, 2300 RA Leiden, The Netherlands 
    \and 
            National Radio Astronomy Observatory, 520 Edgemont Road, Charlottesville VA 22903, USA 
    \and 
            Independent Researcher, Gothenburg, Sweden 
            }

   \date{Received ; accepted }

    \abstract
    {We present NOEMA observations of the atomic carbon fine-structure transitions, [C{\tiny I}](1--0) and [C{\tiny I}](2--1), together with molecular CO lines ($J_{\rm up}$=2 to 7) and the underlying 1-, 2-, and 3-mm continuum, and high angular-resolution ($\sim 0.1''$) ALMA Band 7 continuum imaging for a sample of seven $z=2-4$ dusty star-forming galaxies (DSFGs). We combine these observations with previously available CO measurements spanning multiple rotational transitions, including the ground state CO(1--0) line. The high resolution ALMA Band 7 imaging reveals a diversity of morphologies, from compact and elongated structures, to complex and multi-component systems. Using both [C{\tiny I}] transitions, we find that the atomic carbon excitation temperatures $T_{\rm ex}$ vary between $15\pm3$ and $32\pm 9$ K and that the [C{\tiny I}] gas masses are within $[3.5 - 8.0] \times 10^7 \, M_\odot$ with $> 3\sigma$ significance. In the relationship between the [C{\tiny I}](1--0) and CO(1--0) luminosities, our sources populate the higher end of the relation with ratios comparable to what is found for $z > 2$ DSFGs. Adopting standard conversion factors, the molecular gas masses derived from [C{\tiny I}](1--0) and CO(1--0) agree within $6-15\%$. We model the CO spectral line energy distributions (SLEDs) using a single- and two-component LVG model, finding diverse excitation conditions across the sample, with molecular gas densities spanning $\log(n_{\rm H_2}/{\rm cm^{-3}}) \sim 2.5 - 5.3$ and kinetic temperatures of $\sim 16-400$~K. Using two [C{\tiny I}], mid- and high-$J$ CO, and infrared luminosities, we further probe the properties of the interstellar medium, namely the density and radiation field intensity, finding a distribution comparable to that of similar DSFGs in the literature.} 

    \keywords{galaxies: evolution {---} galaxies: star formation {---} galaxies: high-redshift {---} galaxies: ISM {---} radiative transfer}

\maketitle
%
\section{Introduction}
Dusty star-forming galaxies (DSFGs) are among the most intensely star-forming systems in the Universe, with star formation rates (SFRs) reaching $\sim 1000 \, M_\odot \rm \, yr^{-1}$, much of which is heavily obscured by dust \citep{carilli2013,casey2014, hodge2020}. These galaxies are particularly abundant at $z\sim 1-4$ \citep[e.g.,][]{dudzeniciute2020, zavala2021}, around the peak of cosmic star formation rate density, commonly known as the cosmic noon \citep{madau2014}. Star formation is typically fueled by cold molecular gas \citep[e.g.,][]{Saintonge2022}, with the intense star formation observed in DSFGs being sustained by particularly massive gas reservoirs \citep[$M_{\rm mol} \sim 10^{10-11} \, M_\odot$, e.g.,][]{tacconi2008, ivison2011, riechers2011c}, making them important laboratories to investigate the processes governing star formation and the evolution of massive galaxies in the early Universe.

The molecular gas reservoirs of DSFGs are commonly traced through the rotational transitions of carbon monoxide ($^{12}$CO, hereafter CO), the second most abundant molecule after molecular hydrogen ($\rm H_2$). Since $\rm H_2$ is not polar and its rotational transitions are difficult to excite under typical conditions of the cold interstellar medium (ISM), CO provides a more accessible probe of the molecular gas \cite[e.g.,][]{carilli2013}. Low-$J$ CO transitions, particularly the ground state CO(1--0), trace the bulk of the cold molecular gas reservoir and gas densities of $\geq 10^2 \, \rm cm^{-3}$ \cite[e.g.,][]{Saintonge2017, prajapati2026a}. Higher-$J$ transitions ($J \geq 7$) are sensitive to warmer and denser gas components associated with star-forming regions \citep[e.g.,][]{weiss2007, carilli2013, yang2017, gururajan2022}. Combining observations of multiple CO transitions allows to build CO spectral line energy distributions (SLEDs) and derive key constraints on the physical properties of the molecular gas, including its kinetic temperature and density \citep[e.g.,][]{weiss2007, riechers2013, yang2017, harrington2025}.  

Neutral atomic carbon provides a complementary probe of the cold ISM through the two transitions [C{\small I}]($\rm ^3P_1$-$\rm ^3P_0)$ and [C{\small I}]$\rm (^3P_2$-$\rm ^3P_1)$  - hereafter [C{\small I}](1--0) at $\nu_{\rm rest} = 492$~GHz and [C{\small I}](2--1) at $\nu_{\rm rest} = 809$~GHz lines, respectively. Due to the fact that [C{\small I}] is optically thin for the bulk of the H$_2$ gas, the detection of [C{\small I}] is eased in intense starbursts, and its low excitation temperature ($\rm \sim 24 \, K$) enables to trace cold gas effectively \citep{dunnne2022, gururajan2023}. By obtaining both transitions, one can estimate the excitation temperature of the atomic carbon in the ISM \citep{stutzki1997}, which can then be used to obtain the [C{\small I}] gas mass \citep{weiss2005}. Observations and theoretical models have also shown that [C{\small I}] arises from the same volume as CO(1–0) \citep{Papadopoulos2004,offner2014, perez-beaupuits2015}, making neutral carbon an alternative tracer of the molecular gas that, unlike CO, is also less affected by the destructive impact of cosmic rays \citep{bisbas2017}. Nevertheless, it is still subject to assumptions on the carbon abundance \citep{dunne2021}.  

Thermal dust emission provides an additional probe of the cold ISM in DSFGs. Dust grains absorb ultraviolet and optical radiation emitted by young forming stars and re-emit this energy at longer wavelengths. Modeling dust spectral energy distributions (SEDs), allows to estimate the dust properties (temperature and mass) and infer infrared luminosities that are proportional to SFRs---in the absence of AGN contribution. Furthermore, the dust continuum emission has been widely used as an alternative tracer of molecular gas reservoirs through the adoption of gas-to-dust ratios or through empirical calibrations of long-wavelength continuum luminosities \citep[e.g.,][]{scoville2016, dunnne2022}. 

Combining information from CO, [C{\small I}], and dust enables to obtain a more comprehensive view of the cold ISM in the extreme environments of high-$z$ DSFGs, as each tracer provides complementary constraints on its physical properties \citep{harrington2021}. In particular, by comparing the excitation conditions of the molecular gas with those inferred from [C{\small I}] and the thermal properties of the dust gives access into the interplay between the different ISM components and the processes governing their physical conditions. Furthermore, comparing the [C{\small I}]/CO ratio has been shown to be a good tracer of the density of the ISM \citep[e.g.,][]{yang2017, valentino2020}. 

In recent years, extensive spectroscopic surveys of high-$z$ DSFGs have considerably expanded our understanding of their molecular gas reservoirs and ISM properties through dedicated large programs. In particular, large molecular line surveys have provided detections of multiple CO transitions and, in some cases, [C{\small I}] emission, enabling the measurement of robust spectroscopic redshifts \citep[e.g.,][]{reuter2020, neri2020, urquhart2022, cox2023}, as well as investigations of the molecular gas content \citep{berta2023, hagimoto2023, bakx2024a} and thermal dust properties \citep{ismail2023, bendo2023} of these galaxies. Follow-up observations of the ground state CO transition, CO(1--0), of these DSFGs have provided important constraints on the bulk molecular gas reservoirs of DSFGs \citep{stanley2023, frias-castillo2023,prajapati2026a}. Furthermore, dedicated [C{\small I}] follow-up observations of high-$z$ DSFGs have also enabled studies of the neutral carbon excitation and its potential as an alternative tracer of molecular gas \citep{bothwell2017, nesvadba2019, gururajan2023}. 

Building on the success of the $z$-GAL survey done with the NOrthern Extended Millimeter Array (NOEMA) \citep{neri2020, cox2023}, that provided reliable spectroscopic redshifts for a total of 124 {\it Herschel}-selected galaxies, here we present the results of a Pilot Project that further explores the nature and the physical conditions of a sample of seven DSFGs using multiple CO emission lines (from $J_{\rm up}$=1 to 7), both [C{\small I}] transitions, and the dust emission sampled over a wide frequency range from the far-infrared to the radio regime. 

The structure of this paper is as follows. In Sect. \ref{section:sample}, we describe the sample selection, the observations, and the data reduction. In Sect. \ref{sec:data-products}, we present the data products, highlighting the properties of the sources' morphology and the spectral line characteristics. In Sect. \ref{sec:modeling}, we outline the main results obtained on the derivation of the physical properties of the DSFGs, and a thorough analysis of the CO, [C{\small I}], and dust continuum emission follows in Sect. \ref{sec:discussion}.  Finally, in Sect. \ref{section:conclusion}, we summarize the main conclusions and outline future prospects. Throughout the paper, we adopt a spatially flat Lambda Cold Dark Matter ($\Lambda$CDM) cosmology with $H_0$ = 67.4 km s$^{-1}$ Mpc$^{-1}$ and $\Omega_M$ = 0.315 \citep{planck2018}.


\section{Sample and observations}\label{section:sample}
\subsection{Sample}
The seven sources studied in this paper, spanning the redshift range of $z=2-4$, were observed as part of the $z$-GAL survey \citep{neri2020, cox2023}. Six sources (HerBS-43a \& b, HerBS-58, HerBS-70E \& W, and HerBS-113) are included in the $z$-GAL Pilot Program \citep{neri2020} and HerBS-85 was measured in the $z$-GAL Large Program \citep{cox2023}, yielding for each of them robust spectroscopic redshifts through the detection of CO(3--2), CO(4--3), CO(5--4), and [C{\small I}](1--0) emission lines. These sources (with the exception of HerBS-85) were subsequently observed with the Karl G. Jansky Very Large Array (VLA) by \cite{stanley2023}, providing measurements for the CO(1--0) emission line, while the underlying radio continuum was detected in HerBS-43 (a and b) and HerBS-70E only. 

\begin{table}[t!]
\centering
\small
\caption{The sample} 
\label{tab:sample}
\begin{tabular}{lccr}
\hline \hline
\multirow{2}{*}{Source} & \multirow{2}{*}{$z_{\rm spec}$} & RA & \multicolumn{1}{c}{Dec.} \\
                        &                                 & \multicolumn{2}{c}{(J2000)} \\
 \hline
\\[-0.8em]
HerBS-43a   &   3.2121  &   13:24:18.8 &   32:07:54.4  \\
HerBS-43b   &   4.0543  &   13:24:19.2 &   32:07:49.2  \\
HerBS-58    &   2.0842  &   13:03:33.2 &   24:46:42.3  \\    
HerBS-70E   &   2.3077  &   13:01:40.3 &   29:29:16.2  \\
HerBS-70W   &   2.3115  &   13:01:39.3 &   29:29:25.2  \\
HerBS-85    &   2.8181  &   11:47:52.9 &   $-$00:58:32.0 \\
HerBS-113   &   2.7870  &   13:12:11.3 &   32:38:37.8  \\
\hline
\end{tabular}
\parbox{\linewidth}{{\bf Note.} The coordinates and $z_{\rm spec}$ are from \cite{neri2020} and from \cite{cox2023} for HerBS-85 (with the revised $z_{\rm spec}$ - see Sect.\ref{sec:spectral-lines}).}
\end{table}

\subsection{NOEMA Observations} \label{sec:observations}
Follow-up observations of the seven $z$-GAL sources were done through three NOEMA programs specifically aimed at studying the [C{\small I}](1--0) and [C{\small I}](2--1) emission lines. The observations presented in this paper are summarized in Table~\ref{tab:observations-log}. 

The first project, W20CW (PI: I. Cortzen), was designed as a pilot study to measure the [C{\small I}](1--0) and [C{\small I}](2--1) emission lines, together with the nearby CO(4--3) and CO(7--6), in HerBS-43b, HerBS-58, HerBS-70E, HerBS-70W, and HerBS-113. It is noted that HerBS-43a, which is in the same field of view as HerBS-43b, has a lower redshift ($z=3.2121$), and was therefore not observed in the [C{\small I}] emission lines (Table~\ref{tab:observations-log} and Sect. \ref{sec:final-dataset}). 
The observations were carried out between December 3 and 26, 2020 and on January 7, 2021 in the 3- and 1-mm bands with nine to eleven antennas using the D configuration. 

\begin{table}[t!]
\centering
\small
\caption{Observation log of the three NOEMA programs} 
\label{tab:observations-log}
\begin{tabular}{lllcc}
\hline \hline
\multirow{2}{*}{Source} & \multirow{2}{*}{Band} & \multicolumn{1}{c}{\multirow{2}{*}{Transition(s)}} & 
$t_{\rm obs}$ & Beam \\ 
 &   & \multicolumn{1}{c}{}  & [hrs]  & $[^{\prime \prime}]$ \\ \hline
\\[-0.8em]
\multicolumn{5}{c}{W20CW -- D configuration}                       \\ [0.3em] \hline 
\\ [-0.9em]
HerBS-43a$\dagger$  & 3mm & CO(3--2)             & ---  &  $2.4 \times 2.0$                    \\
                    & 1mm & CO(6--5)             & ---  &  $1.6 \times 1.3$                    \\
HerBS-43b           & 3mm & CO(4--3), [C{\tiny I}](1--0) & 2.2  & $2.2 \times 1.8$      \\
                    & 1mm & CO(7--6), [C{\tiny I}](2--1) & 3.4  & $1.7 \times 1.3$            \\
HerBS-58            & 1mm & CO(7--6), [C{\tiny I}](2--1) & 1.6  & $2.3 \times 0.9$                     \\
HerBS-70E           & 1mm & CO(7--6), [C{\tiny I}](2--1) & 1.5  & $2.2 \times 0.7$                     \\
HerBS-70W$\ddagger$ & 3mm & \makecell[l]{CO(4--3)\\{}[C{\tiny I}](1--0)} & 1.0  &  \makecell[c]{$1.9 \times 1.5$\\$1.8 \times 1.3$} \\                    
HerBS-113           & 3mm & CO(4--3), [C{\tiny I}](1--0) & 1.2  & $1.7 \times 1.2$                     \\
                    & 1mm & CO(7--6), [C{\tiny I}](2--1) & 1.5  & $ 3.2 \times 1.0$                      \\ \hline
\\[-0.8em]
\multicolumn{5}{c}{E24AM -- C configuration}                          \\ [0.3em] \hline
\\ [-0.9em]
HerBS-58            & 3mm & CO(3--2)             & 1.75 &  $2.2 \times 1.0$                    \\ \hline
\\[-0.8em]
\multicolumn{5}{c}{W25DC -- B \& C configurations}                  \\ [0.3em] \hline
\\ [-0.9em]
HerBS-58            & 3mm & CO(2--1)             & 1.2  &  $2.2 \times 1.8$                    \\
                    & 2mm &\makecell[l]{CO(4--3)\\{}[C{\tiny I}](1--0)} & 1.2  & \makecell[c]{$1.6 \times 1.3$\\$1.5 \times 1.2$}   \\
                    & 1mm & CO(6--5)             & 1.5  &  $2.3 \times 0.7$                    \\
HerBS-85            & 2mm & [C{\tiny I}](1--0)           & 1.3  &  $2.4 \times 1.0 $                    \\ 
                    & 2mm & CO(5--4)             & 1.5  & $1.4 \times 1.2$  \\
                    & 1mm & CO(7--6), [C{\tiny I}](2--1) & 5.0  & $3.5 \times 0.8$ 
 \\ \hline
\end{tabular}

\parbox{\linewidth}{\footnotesize {\bf Notes.} $^\dagger$ HerBS-43a was not a primary target of the W20CW program, but is in the field of view of HerBS-43b. $^\ddagger$ HerBS-70E and 70W were observed in the same setup for CO(7--6) and [C{\tiny I}](2--1). The synthesized beam corresponds to the spectral cubes using natural weighting.}
\end{table}

Following these observations, it was found that HerBS-58 exhibited a double-peaked [C{\small I}](1--0) line profile, while the CO emission was strongly dominated by the redshifted velocity component \citep{neri2020, stanley2023}, making HerBS-58 a potential CO-dark galaxy. Further analysis of the $z$-GAL data revealed another likely candidate, HerBS-85, where the CO(5--4) emission line only shows the red-shifted part of the double-Gaussian profile of the [C{\small I}](1--0) \citep{cox2023}. These apparent discrepancies between the CO and [C{\small I}] emission lines in both HerBS-58 and HerBS-85 motivated further observations to improve the quality of the data and investigate their nature.   

Initial follow-up observations were obtained through the Director's Discretionary Time Project E24AM (PI: P. Cox), targeting the CO(3--2) transition of HerBS-58 to obtain a high quality line profile. The observations took place on April 28, 2025 in the 3-mm band with twelve antennas in the C configuration.    

More comprehensive follow-up observations were obtained for HerBS-58 and HerBS-85 as part of Project W25DC (PI: D. Ismail), targeting several CO and the two [C{\small I}] transitions, with the dual aim of improving the sensitivity of previously observed transitions and increasing the available line emissions (Table~\ref{tab:observations-log}). The observations were carried out on November 29, and December 2 and 8, 2025 in the 2-mm band using the C configuration, and then on January 3 and 4, and March 23 and 28, 2026, in the 3- and 1-mm bands using the B configuration, both with twelve antennas. Further details on the NOEMA observations are provided in Table~\ref{tab:observations-log}.

\begin{figure*}[ht!]
    \centering
    \includegraphics[width=0.8\linewidth]{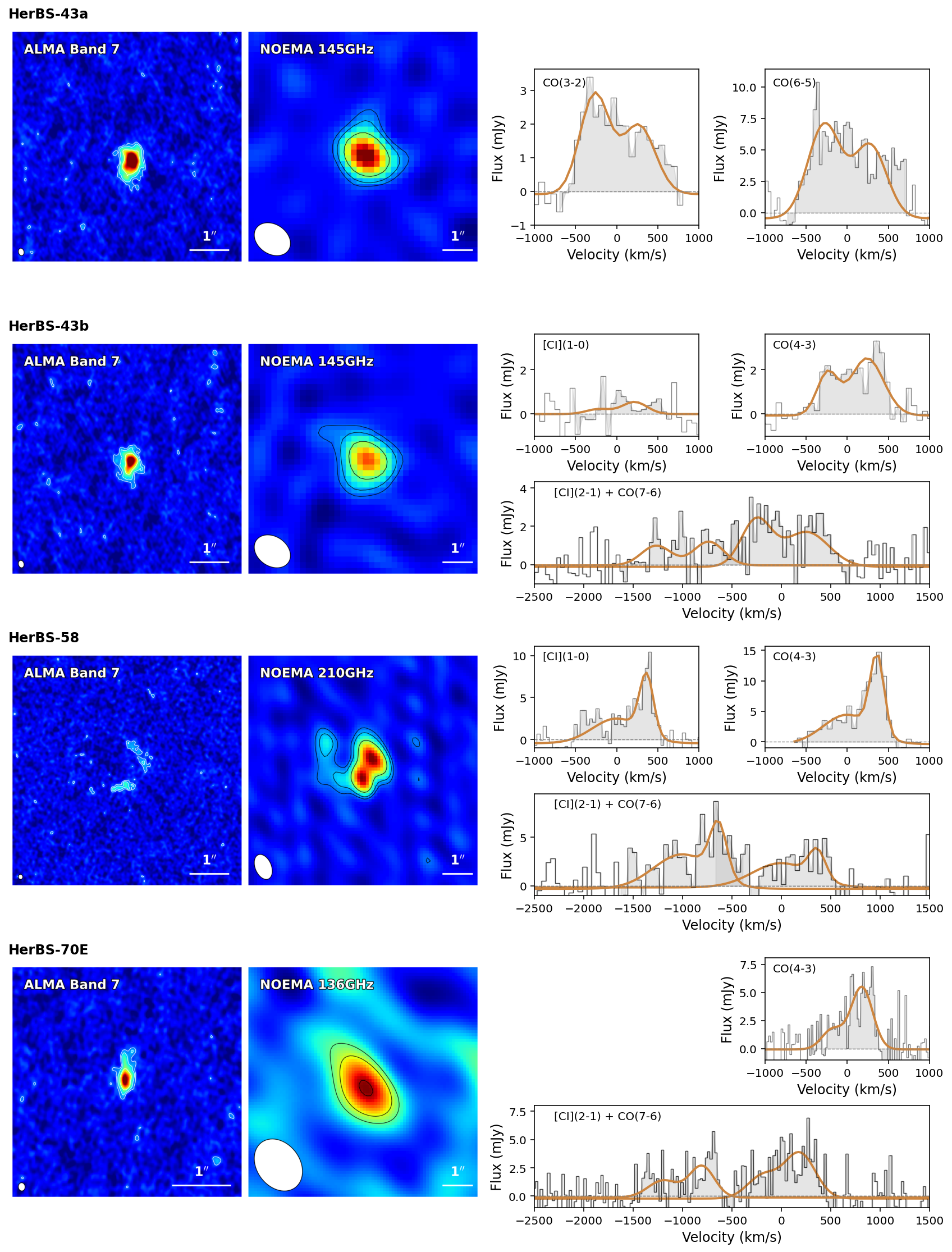}
    \caption{Continuum imaging and emission line spectra of the targeted sources in this work. From left to right, each row shows the ALMA Band 7 continuum map except for HerBS-70W, the highest angular resolution NOEMA continuum map, and the new spectra obtained for [C{\tiny I}] transitions together with the mid- and high-excitation CO lines. In both continuum maps, the contour levels correspond to 3-, 5-, and 10-$\sigma$ ($\sigma$ being the rms of each map). The synthesized beams and the $1^{\prime\prime}$ spatial scale are shown in the lower corners of each continuum plot. For each emission line, the best-fit Gaussian profile is shown in orange curves. All spectra are plotted as a function of velocity, centered at the redshift of each source, with the exception of the [C{\tiny I}](2--1) line, which is displayed on the same velocity axis as CO(7--6).}
    \label{fig:morphology-spectra}
\end{figure*}

\begin{figure*}[h!]
    \ContinuedFloat
    \centering
    \includegraphics[width=0.8\linewidth]{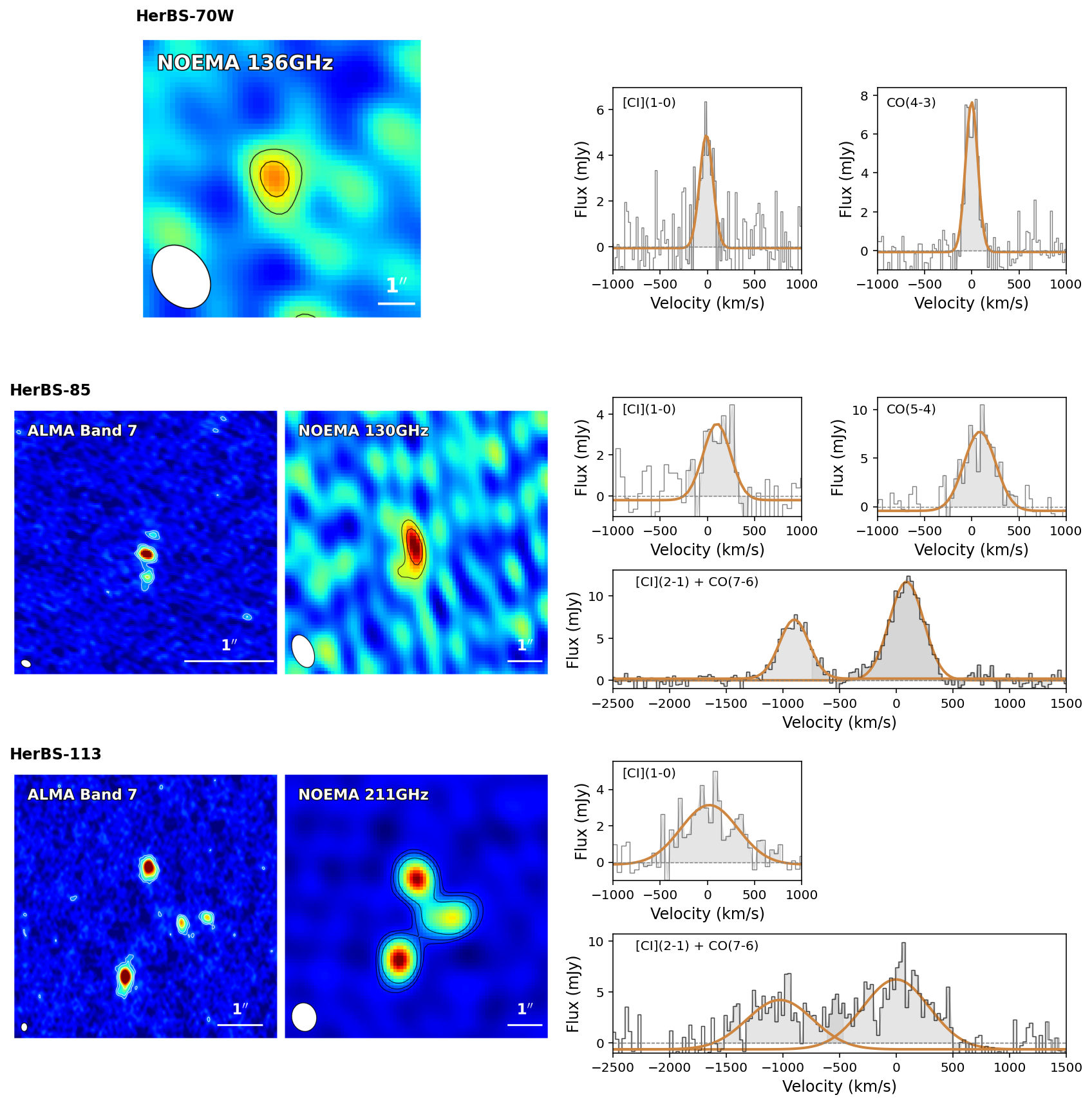}
    \caption{Continued.}
\end{figure*}

For all three projects, the observing conditions were on average excellent with an atmospheric phase stability of typically 10--40~deg. RMS and 2--5~mm of precipitable water vapor. The correlator was operated in the low resolution mode to provide spectral channels with a nominal resolution of 2~MHz. The three different configurations (B, C, and D) of the array yield angular resolutions between 0.7 and $3''$ at 1-mm, 1.2 and $2.4''$ at 2-mm, and, 1 and $\sim 2''$ at 3-mm.  The phase and amplitude calibrators were J1310+323, 3C273, J1321+22 and J2010+723 1328+307, and the absolute flux calibrators MWC349 and LkH$\alpha$101. The data were calibrated, averaged in polarization, mapped and analyzed with the GILDAS software package \texttt{mapping}\footnote{\href{https://www.iram.fr/IRAMFR/GILDAS/index.html}{https://www.iram.fr/IRAMFR/GILDAS/index.html}}. The absolute flux calibration was estimated to be accurate to within 10\%. 

\subsection{ALMA Continuum Observations} \label{sec:ALMA-observations}
The sources of our sample were observed as part of the ALMA projects ADS/JAO.ALMA 2024.1.01570.S (PI: H. Algera) in Cycle 11 and ADS/JAO.ALMA 2025.1.00326.S (PI: G.J. Bendo) in Cycle 12 to obtain short integration Band 7 continuum observations of \textit{Herschel}-selected high-$z$ galaxies with robust spectroscopic redshifts (including all the $z$-GAL sources). The full analysis of these data will be presented in Bakx et al. (in prep.). The sources were observed at 291~GHz (HerBS-58 and HerBS-70E) and 340~GHz (HerBS-43, HerBS-85 and HerBS-113) for total on-source times of $\sim 3.0$~mins with $4\times 128$ dual polarization channels covering a bandwidth of 7.875~GHz with a 8~GHz sideband separation. Observing conditions were excellent for all the observations, which were carried out with 45 antennas and a maximum baseline of 3.7~km, yielding angular resolutions of $\sim 0.1''$ using a robust = 2.0 weighting, and a typical continuum sensitivity between 60 and $\rm 150 \, \mu Jy$. The ALMA data were reduced and imaged using the Common Astronomy Software Application \citep[CASA; v6.5.4.9][]{McMullin2007, CASA-Team2022}. The final maps of each of source are presented in Fig.~\ref{fig:morphology-spectra}, revealing their detailed morphology.

\subsection{Final dataset and notes on individual sources}\label{sec:final-dataset}
The final dataset combines the new observations obtained on the seven $z=2-4$ DSFGs from the three new NOEMA projects (Sect.~\ref{sec:observations}) and the ALMA continuum observations (Sect.~\ref{sec:ALMA-observations}), with the NOEMA and VLA observations from \cite{neri2020}, \cite{cox2023}, and \cite{stanley2023}. Owing to differences in observing setup and spatial coverage, the line coverage is not uniform across the sample. The available CO emission line observations range from CO(1--0) to CO(7--6), although the lines covered vary between sources. Six sources are observed in [C{\small I}] with five sources observed in both [C{\small I}](1--0) and [C{\small I}](2--1). We list the properties of the emission lines in each source in Table \ref{tab:emission-lines} and provide hereafter additional notes on some sources.

\begin{itemize}
    \item HerBS-43a ($z$=3.2121), which lies in the same field as HerBS-43b ($z=4.0543$), was detected in the CO(3--2) and CO(6--5) emission lines within the same setups as HerBS-43b in project W20CW. We note that in the case of HerBS-43a, the CO(7--6) and [C{\small I}](2--1) are shifted at 191.5 and 192.1~GHz, respectively, that are not covered by the NOEMA bands.
    \item HerBS-58: the two datasets containing the [C{\small I}](1--0) emission line from \cite{neri2020} and the W25DC observations were combined using the phase-tracking center of the former as a common reference position. The relevant spectral range was extracted and aligned in velocity prior to combination.  For the CO(4--3), the two datasets were not combined as the sensitivity of the observations reported in \cite{neri2020} was substantially lower than the current ones.
    \item HerBS-70W ($z$=2.3115) and HerBS-70E ($z=2.3077$) lie within the same field and were covered by the same W20CW observing setup in the 1-mm band. However, the large spatial offset between the two sources ($\sim 16.5''$) places HerBS-70W outside the usable field of view in this band. Consequently, this source does not have measurements for the CO(7--6) and [C{\small I}](2--1) emission lines.   
    \item HerBS-85: The [C{\small I}](1--0) and CO(5--4) observations from W25DC were combined with those from \cite{neri2020} after recentering the data to a common phase-tracking center. The relevant spectral ranges were extracted and aligned in velocity space prior to combination. 
\end{itemize}

\section{Data products}\label{sec:data-products}
In Fig. \ref{fig:morphology-spectra} we show the images of the dust continuum emission obtained from the ALMA Band~7 and NOEMA Band~3 observations, as well as selected CO and [C{\small I}] emission lines. In this section, we review the morphology of each source, as revealed by the high-angular resolution dust emission images, comment about their nature (Sect.~\ref{sec:source-morphology}), and highlight the characteristics of their line profiles in Sect.~\ref{sec:spectral-lines}. 

\subsection{Sources' morphology}\label{sec:source-morphology}
The high-angular resolution ($\sim 0.1''$) of the ALMA Band 7 images reveal further the details of the complex morphology for some of the sources that were partially resolved in the VLA CO(1--0) moment-0 maps of \cite{stanley2023} and in the new NOEMA 1-mm continuum maps, both with resolutions of $\sim 1.0'' \times 0.6''$ (e.g., HerBS-58). Hereafter, we comment on each source individually. 

\begin{itemize}
    \item HerBS-43a \& b: These sources that have different redshifts are separated by $7.7''$ and lie within the same field-of-view of the ALMA and NOEMA continuum images. Both show slight elongation along the North-South direction, with HerBS-43a being the strongest and most extended ($\sim 1''\times 0.5''$ or $\rm 8~kpc\times4~kpc$).
    \item HerBS-58: Both the ALMA and NOEMA continuum images reveal a complex morphology that was already seen in the CO(1--0) moment-0 map \citep{stanley2023}. To the West, there are two extended ($\sim 2''$), separated arc-like structures, showing each two emission peaks in the ALMA map, forming a V-like shape that is pointing towards the West. A weaker peak is seen to the East in the ALMA, NOEMA and VLA data with possible emission linking it to the arc-like features. This complex arc-like morphology is the result of gravitational amplification, as there is evidence of a reddish galaxy in the UKIDSS K band at the position of HerBS-58 (see Fig.~\ref{fig:optical-overlay}). Deeper, higher-angular resolution line mapping is needed to further anchor the properties of this galaxy in the source plane.          
    \item HerBS-70E \& W: These sources are part of a binary system at $z=2.31$, with a large separation of $16.5''$ (or a projected distance of $\rm \sim 140~kpc$), belonging to a $z=2.31$ protocluster, with the East component hosting an active galactic nucleus \citep{bakx2024b}. The high-angular resolution ALMA continuum map shows that HerBS-70E is elongated along the North-South direction, with a weaker structure extending towards the North. HerBS-70W was at the border of the ALMA field-of-view measurements and the data could therefore not be used. Both HerBS-70E and W remain unresolved in the current NOEMA data. 

    \setlength{\tabcolsep}{2pt}
\begin{table*}[]
\centering
\tiny 
\renewcommand{\arraystretch}{1.3}
\caption{Measured line fluxes of the CO and [C{\tiny I}] emission lines.}



\label{tab:emission-lines}
\begin{tabular}{lccccccccc}
\hline \hline
 & 
  \multicolumn{9}{c}{Line flux (Jy km s$^{-1}$)} \\ \cline{2-10} 
\multirow{-2}{*}{Source} &
  $\ddagger$ CO(1--0) &
  CO(2--1) &
  CO(3--2) &
  CO(4--3) &
  CO(5--4) &
  CO(6--5) &
  CO(7--6) &
  {[}CI{]}(1--0) &
  {[}CI{]}(2--1) \\ \hline
HerBS-43a &
  $0.37 \pm 0.10$ &
  --- &
  $2.6 \pm 0.3$ &
  $5.5 \pm 0.8$  $^\dagger$ &
  $6.7 \pm 0.8$  $^\dagger$ &
  $6.7 \pm 0.7$ &
  --- &
  --- &
  --- \\
HerBS-43b$^+$ &
  $0.06 \pm 0.03$ &
  --- &
  --- &
  $1.9 \pm 0.3$ &
  $1.5 \pm 0.3$ $^\dagger$ &
  $4.8 \pm 0.9$ $^\dagger$ &
  $1.9 \pm 0.6$ &
  $0.3 \pm 0.3$ &
  $0.9 \pm 0.4$ \\
HerBS-58 &
  $0.82 \pm 0.19$ &
  $3.7 \pm 0.6$ &
  $5.0 \pm 0.5$ &
  $6.2 \pm 0.6$ &
  --- &
  $2.9 \pm 0.5$ &
  $2.4 \pm 0.7$ &
  $3.6 \pm 0.4$ &
  $3.8 \pm 0.7$ \\
HerBS-70E &
  $0.32 \pm 0.09$ &
  --- &
  $1.8 \pm 0.5$ $^\dagger$ &
  $2.4 \pm 0.6$ &
  --- &
  --- &
  $2.4 \pm 0.7$ &
  $3.5 \pm 0.7$ $\dagger$ &
  $1.5 \pm 0.7$ \\
HerBS-70W &
  $0.17 \pm 0.04$ &
  --- &
  $1.7 \pm 0.3$ $^\dagger$ &
  $1.3 \pm 0.2$ &
  --- &
  --- &
  --- &
  $0.9 \pm 0.2$ &
  --- \\
HerBS-85 &
  --- &
  --- &
  $2.3 \pm 0.5$ $^\star$ &
  --- &
  $3.4 \pm 0.5$ &
  --- &
  $4.4 \pm 0.3$ &
  $1.4 \pm 0.3$ &
  $2.3 \pm 0.4$ \\
HerBS-113 &
  $0.77 \pm 0.16$ &
  --- &
  $6.1 \pm 1.2$ $^\dagger$ &
  --- &
  $11.4 \pm 1.2$ $^\ast$ &
  --- &
  $5.0 \pm 0.8$ &
  $2.5 \pm 0.4$ &
  $3.6 \pm 0.8$ \\ \hline
\end{tabular}
\parbox{\linewidth}{\footnotesize {\bf Notes.} $^\ddagger$ CO(1-0) emission line fluxes from \citet{stanley2023}. $^\dagger$ Line fluxes from \citet{neri2020}. $^\star$ Lines refit with a single Gaussian using the extracted spectrum from \citet{neri2020}. $^\star$ Line fluxes from \citet{cox2023}. $^+$ We do not use the CO(6--5) line flux for HerBS-43b in our further analysis as its value is uncertain due to a short on-source time (see details in Appendix \ref{app:herbs-43b}).}
\end{table*}
    
    \item HerBS-85: Elongated along the north-south direction in both the NOEMA and ALMA continuum images, HerBS-85 shows in the higher angular resolution ALMA image a strong central peak with two weaker components to the South and the North. There is no evidence for a foreground lensing galaxy in either the {\it HST} or {\it HSC} images, although there are very faint {\it HST} sources nearby that have different morphologies and could be unobscured counterparts (Fig~\ref{fig:optical-overlay}). The overall morphology of HerBS-85 is reminiscent of an edge-on disk galaxy with a bright active nuclear region. 
    \item HerBS-113: The complex structure of this source is revealed in both the NOEMA and ALMA data, showing two bright peaks to the North and South-East, separated by $\sim 2.5''$ (or a projected distance of $\rm \sim 20 \, kpc$ at $z$=2.787), and a weaker component to the West that is resolved into two peaks in the ALMA data that are separated by $\sim 0.6''$ (or $\rm \sim 5 \, kpc$). There is no evidence from available UKIDSS or LS~{\it g-r-z} images for a foreground galaxy along the line of sight of HerBS-113 (Fig.~\ref{fig:optical-overlay}), which implies that this source is unlensed. HerBS-113 is therefore likely to be a galaxy group with four members. Using the NOEMA spectral cube of the CO(7--6) and [C{\tiny I}](2--1) lines, where the three counterparts are resolved, we confirm that the individual components have similar redshifts as shown in Fig.~\ref{fig:HerBS-113-sep-components}.
\end{itemize}

\subsection{Spectral line characteristics}\label{sec:spectral-lines}
The spectral emission lines were fitted with either a single- or a double-Gaussian profile depending on the observed line properties. The fitting was performed using the non-linear least-squares optimization routine \texttt{curve\_fit} from the \texttt{scipy.optimize} python library \citep{2020SciPy-NMeth}. We used the spectroscopic redshifts obtained in the $z$-GAL programs to constrain the peak positions of each emission line. In the following, we list specific source-fitting procedures that were performed and summarize the results in Table \ref{tab:emission-lines}.

\begin{itemize}
    \item HerBS-43a: The CO(3--2) and CO(6--5) transitions were fitted independently using double-Gaussian profiles. We assumed that the two Gaussian components are symmetrical about the systemic velocity with independent amplitudes and line widths.   
    \item HerBS-43b: The CO(4--3) transition was first fitted using a double-Gaussian profile, providing a reference for the other transitions. The resulting separation of components and line widths were used to constrain the CO(7--6) fit allowing for variations of $10-20\%$, while leaving the amplitude as a free parameter. The [C{\small I}](1--0) and [C{\small I}](2--1) were fitted with a double Gaussian model with common line widths for both components. The component separation and line widths were fixed using the CO(4--3) fit, reducing the number of free parameters in both transitions that exhibit low S/N. 
    \item HerBS-58: To obtain a consistent kinematic decomposition, particularly for the blended CO(7--6) and [C{\tiny I}](2--1) transitions, the CO lines from $J_{\rm up} = 2$ to $J_{\rm up} = 6$ were stacked in velocity space and fitted with two Gaussian components. The resulting central peaks and line widths were then used as a template for fitting all the individual CO and [C{\tiny I}] transitions. It is noted that the new, higher-quality [C{\tiny I}](1--0) spectrum displays a profile that is comparable to the CO emission lines, with a red-shifted component that is $\sim 4 \times$ stronger than the blue-shifted one in both lines. Under the adopted fitting procedure, the improved spectra do not require the previously suspected CO-faint component. (see Sect.~\ref{sec:observations}). 
    \item HerBS-70E: The CO(4--3) emission was fitted with a double-Gaussian profile, with the two components positioned symmetrically on the systemic velocity and was allowed to have independent amplitudes and line widths. The separation of the best-fit components and widths was subsequently used as priors to fitting the CO(7--6) and [C{\tiny I}](2--1) transitions, allowing them to vary within $10-20\%$. 
    \item HerBS-70W: Both CO(4--3) and [C{\tiny I}](1--0) were fitted independently using single Gaussian profiles, without additional constraints imposed between the transitions. 
    \item HerBS-85: The observed CO and [C{\tiny I}] transitions were fitted independently using single Gaussian profiles centered on the source's spectroscopic redshift, which has been slightly revised compared to the value derived in \cite{cox2023} i.e., $z_{\rm spec}=2.8181 \pm 0.0001$ instead of $z_{\rm spec}=2.8169$. While the CO and [C{\tiny I}] lines are comparable, there is an indication of a very weak blue-shifted component in the CO(7--6) spectrum. Overall, there is no clear evidence for CO-dark gas. 
    \item HerBS-113: All CO and [C{\tiny I}] lines were modeled using single-Gaussian profiles, including the CO(3--2) and CO(5--4) transitions obtained in \cite{neri2020}. The CO(3--2) line, having the highest S/N ratio among the observed transitions, was fitted independently and the resulting width was used as a reference for the remaining lines. While the CO(7--6) and [C{\tiny I}](2--1) transitions are not fully blended, they exhibit an overlap in velocity space. We therefore fitted both transitions simultaneously using two Gaussian components, each representing one transition, to better disentangle their respective contributions. Their central velocities were allowed to vary within $10-20\%$ around their expected positions, while the line widths were constrained to within $10 \rm \, km\, s^{-1}$ of the CO(3--2) width. 
\end{itemize}

The line fluxes were converted to line luminosities ($L_{\rm line}$) using the \citet{solomon2005} formalism:
\begin{equation}\label{eq:line-flux}
     L_{\rm line} \, [L_\odot] = 1.04 \times 10^{-3} \, S_\nu \Delta v \, D_L^2 \, \nu_{\rm obs}
\end{equation}
\noindent where $S_\nu \Delta v \, [\rm Jy \, km \, s^{-1}]$ is the integrated line intensity, $D_L \, [\rm Mpc]$ is the luminosity distance, and $\nu_{\rm obs} \, [\rm GHz]$ is the observed frequency. The line luminosity is commonly computed in units of $\rm K \, km \, s^{-1} \, pc^2$ and is expressed as: 
\begin{equation}\label{eq:lprime}
     L^\prime_{\rm line} \, [{\rm K \, km \, s^{-1} \, pc^2}] = 3.25 \times 10^{7} \, S_\nu \Delta v \, \nu_{\rm obs}^{-2} \, D_L^2 \, (1+z)^{-3},
\end{equation}
\noindent where $L^\prime_{\rm line}$ is proportional to the brightness temperature.

\subsection{Continuum flux densities}\label{sec:continuum-fluxes-data}
The continuum emission of our sources is sampled from the far-IR to the millimeter regime through a combination of previous observations and newly obtained ones. All sources have available \textit{Herschel}-SPIRE photometry at 250, 350, and 500~$\mu$m \citep{eales2010herschel, nayyeri2016candidate, bakx2018}, as well SCUBA-2 measurement at 850~$\mu$m \citep{bakx2020b}. In addition, the sources of our sample were previously observed with NOEMA in the 2- and 3-mm bands \citep{neri2020, cox2023} and three of them (HerBS-43a, HerBS-43b, and HerBS-70E) were also detected in the radio continuum \citep{stanley2023}. For the multiples in the field of view, HerBS-43 (a and b) and HerBS-70 (E and W), the \textit{Herschel}-SPIRE and SCUBA-2 flux densities were separated by computing their relative contributions \citep{stanley2023}. 

The new NOEMA and ALMA observations provide additional continuum measurements across the 0.8-, 1-, 2-, and 3-mm bands, extending the wavelength coverage and improving the sampling of the dust emission along the Rayleigh-Jeans (RJ) tail. The number and observed frequencies of the available NOEMA continuum measurements vary between sources, depending on the spectral tunings adopted for the targeted CO and [C{\tiny I}] transitions. The compiled continuum flux densities for all sources are summarized in Appendix \ref{app:cont-fluxes} and are provided at the CDS\footnote{a link will eventually be provided here}.

\begin{table*}[]
\centering
\caption{[C{\tiny I}] excitation properties and gas masses, and LVG-derived ISM properties from the CO SLEDs.}
\label{tab:physical-properties}
\renewcommand{\arraystretch}{1.1}
\setlength{\tabcolsep}{2.5pt}
\begin{tabular}{lcccccccc}
\hline \hline
\multicolumn{1}{c}{\multirow{2}{*}{Source}} &
\multicolumn{1}{c}{\multirow{2}{*}{$T_{\rm ex,[CI]}$}} &
\multicolumn{1}{c}{\multirow{2}{*}{\shortstack{$M_{\rm [CI]}$ \\ $[10^{7}\,M_\odot]$}}} &
\multicolumn{2}{c}{1-comp LVG} &
\multicolumn{4}{c}{2-comp LVG} \\
\cmidrule(lr){4-5}
\cmidrule(lr){6-9}
& & &
\multicolumn{1}{c}{$\log (T_{\rm kin})$} &
\multicolumn{1}{c}{$\log(n_{\rm H_2})$} &
\multicolumn{1}{c}{$\log (T_{\rm kin}^{\rm c})$} &
\multicolumn{1}{c}{$\log(n_{\rm H_2}^{\rm c})$} &
\multicolumn{1}{c}{$\log (T_{\rm kin}^{\rm w})$} &
\multicolumn{1}{c}{$\log(n_{\rm H_2}^{\rm w})$} \\
\hline

HerBS-43a &
--- &
--- &
$1.5^{+0.3}_{-0.2}$ &
$4.2^{+0.9}_{-0.9}$ &
$1.5^{+0.3}_{-0.3}$ &
$4.2^{+1.5}_{-1.5}$ &
$2.3^{+0.4}_{-0.5}$ &
$4.0^{+1.8}_{-1.4}$ \\ [4pt]

HerBS-43b &
$< 150 $ &
$< 5.6$ &
$1.3^{+0.4}_{-0.2}$ &
$4.9^{+0.5}_{-1.0}$ &
$1.5^{+0.2}_{-0.2}$ &
$4.8^{+1.0}_{-0.9}$ &
$2.4^{+0.4}_{-0.5}$ &
$5.3^{+1.2}_{-1.8}$ \\ [4pt]

HerBS-58 &
$23 \pm 3$ &
$5.7 \pm 0.7$ &
$2.6^{+0.2}_{-0.3}$ &
$2.5^{+0.3}_{-0.3}$ &
$1.5^{+0.3}_{-0.4}$ &
$3.3^{+1.5}_{-0.9}$ &
$2.2^{+0.5}_{-0.5}$ &
$4.0^{+1.7}_{-1.6}$ \\ [4pt]

HerBS-70E &
$15 \pm 3$ &
$8.0 \pm 2.2$ &
$1.4^{+0.4}_{-0.2}$ &
$4.4^{+0.8}_{-1.2}$ &
$1.3^{+0.3}_{-0.3}$ &
$3.0^{+1.7}_{-1.1}$ &
$2.2^{+0.5}_{-0.5}$ &
$3.4^{+2.0}_{-1.2}$ \\ [4pt]

HerBS-70W &
--- &
--- &
$1.2^{+0.2}_{-0.1}$ &
$3.7^{+0.7}_{-0.7}$ &
$1.5^{+0.3}_{-0.3}$ &
$3.5^{+0.9}_{-1.1}$ &
$2.2^{+0.5}_{-0.5}$ &
$3.5^{+2.0}_{-1.3}$ \\ [4pt]

HerBS-85 &
$32 \pm 9$ &
$3.5 \pm 0.9$ &
$1.4^{+0.2}_{-0.1}$ &
$4.9^{+0.4}_{-0.7}$ &
$1.4^{+0.3}_{-0.3}$ &
$2.8^{+1.8}_{-0.9}$ &
$2.4^{+0.4}_{-0.4}$ &
$3.4^{+0.9}_{-1.1}$ \\ [4pt]

HerBS-113 &
$28 \pm 6$ &
$6.2 \pm 1.0$ &
$2.0^{+0.6}_{-0.4}$ &
$2.8^{+0.8}_{-0.5}$ &
$1.3^{+0.3}_{-0.2}$ &
$2.6^{+1.5}_{-0.8}$ &
$1.8^{+0.5}_{-0.3}$ &
$3.2^{+1.4}_{-1.1}$ \\ [4pt]

\hline
\end{tabular}

\parbox{\linewidth}
{\footnotesize {\bf Notes.} All temperatures are given in units of K. $n_{\rm H_2}$ is in units of $\rm cm^{-3}$. }   

\end{table*}

\section{Physical properties of the molecular and atomic gas, and dust emission}\label{sec:modeling}
In this section, we detail the methods used to model the different components of the ISM of the DSFGs in our sample and present the results derived from the available data. We use the [C{\tiny I}] fine-structure lines to estimate the excitation temperature in Sect.~\ref{sec:excitation_temp} and derive the [C{\tiny I}] gas mass in Sect.~\ref{sec:gas-mass-ci}. In Sect.~\ref{sec:sleds}, we detail the SLED modeling of CO emission lines using radiative transfer and the dust properties are derived independently in Sect.~\ref{sec:mbb}. 

\subsection{[C{\tiny I}] excitation temperature}\label{sec:excitation_temp}
We derive the excitation temperature ($T_{\rm ex}$) for the sources where both [C{\tiny I}] lines were detected (HerBS-43b, HerBS-58, HerBS-70E, HerBS-85, and HerBS-113), assuming local thermodynamic equilibrium (LTE) and optically thin emission for both [C{\tiny I}] lines. Using the relation of \citet{stutzki1997}, $T_{\rm ex}$ is derived as follows: 
\begin{equation}
    T_{\rm ex} \, {\rm [K]} = \rm 38.8 \times ln\left(\frac{2.11}{R}\right)^{-1},
\end{equation}
\noindent where $R = L^\prime_{\rm [C{\tiny I}](2-1)} / L^\prime_{[\rm C{\tiny I}](1-0)}$. To estimate the uncertainties of $T_{\rm ex}$, we use the Monte Carlo error propagation. We generate $10^4$ random Gaussian realizations of the line luminosities with a width corresponding to the luminosities' respective uncertainties. For each realization, $T_{\rm ex}$ is estimated yielding a Gaussian distribution from which the uncertainty is then estimated from the 16$\rm ^{th}$ and 84$\rm ^{th}$ percentiles. The results are summarized in Table~\ref{tab:physical-properties}.

We find $T_{\rm ex}$ to vary between $15 \pm 3$ and $32 \pm 9$~K, consistent with the range of [C{\tiny I}] excitation temperatures reported for high-$z$ DSFGs \citep[e.g.,][]{walter2011, bothwell2017, nesvadba2019, valentino2020, gururajan2023, berta2023}. In the case of HerBS-43b, the weak detection of [C{\tiny I}](1--0) emission ($1\sigma$) yields an upper limit of $T_{\rm ex} \leq 150\rm \, K$, which provides little meaningful information on the excitation conditions of the gas. We also note that the impact of the CMB \citep{da2013effect, zhang2016} is small, even for HerBS-70E ($T_{\rm ex} = 15\pm3$) for which the correction of $\sim$1.1~K is within the uncertainty.

The mean $T_{\rm ex} \sim 24$~K of the four sources is lower than that found in \citet{walter2011}, \citet{nesvadba2019}, and \citet{gururajan2023} but similar to that of \citet{valentino2020}. Given the small number of sources with both [C{\tiny I}] transitions in our sample, and the fact that some are systems with multiple components (e.g., HerBS-113) for which the inferred excitation temperature reflects an averaged-out emission from different components, we do not draw any conclusions about the systematic differences with the literature.

\subsection{[C{\tiny I}] gas masses}\label{sec:gas-mass-ci}
\citet{weiss2005} derived the total mass of neutral carbon using the lower fine structure transition, [C{\tiny I}](1--0), assuming optically thin [C{\tiny I}] emission in both transitions and that they are in LTE: 
\begin{equation}
    M_{\rm [C{\tiny I}]} \, [M_{\odot}] = 5.706 \times 10^{-4} \ Q(T_{\rm ex}) \ \frac{1}{3} \ \exp(23.6 \text{K}/T_{\rm ex}) \ L^\prime_{\rm [C{\tiny I}]}
\end{equation}
\noindent where $Q(T_{\rm ex}) = 1 + 3\exp(-23.6 \text{K}/T_{\rm ex}) + 5\exp(-62.5\text{K}/T_{\rm ex})$ is the partition function of [C{\tiny I}], $T_{\rm ex}$ [K] is the [C{\tiny I}] excitation temperature, and $L^\prime_{\rm [C{\tiny I}]}$ [$\rm K \, km \, s^{-1} \, pc^2$] is the [C{\tiny I}](1--0) line luminosity. \citet{weiss2005} note that the total [C{\tiny I}] gas mass inferred from the [C{\tiny I}](1--0) transition depends only weakly on the excitation temperature for $T_{\rm ex} > 20 \rm \ K$ compared to the [C{\tiny I}](2--1) transition (see their Fig.~2). We therefore estimate the [C{\tiny I}] gas masses using only the lower transition given that the derived $T_{\rm ex}$ of our sources are close to 20~K. The uncertainties on $M_{[\rm C{\tiny I}]}$ are estimated using the same method used for $T_{\rm ex}$ in Sect.~\ref{sec:excitation_temp}. The results are summarized in Table~\ref{tab:physical-properties}. 

The derived [C{\tiny I}] gas masses are in the range $(3.5 \pm 0.9)$ to $(8.0 \pm 2.3) \times10^7 \, M_\odot$, consistent with the [C{\tiny I}] masses derived in \citet{berta2023} for $z$-GAL sources. However, they are higher than the values found in \citet[$M_{\rm [C{\tiny I}]} \sim 0.35 - 3.82 \times 10^7 \, M_\odot$]{bothwell2017} and in \citet{nesvadba2019} ($M_{\rm [C{\tiny I}]} \sim 0.8 - 2.0 \times 10^7 \, M_\odot$) for  samples of $z\sim2-5$ DSFGs. While a large part of the $z$-GAL sources are possibly gravitationally lensed, we do not find evidence for it for the sources considered in this study, with the exception of HerBS-58 (Sect.~\ref{sec:source-morphology}). This makes the atomic mass reservoir of our sources larger than the average found in the literature for unlensed $z\sim2-4$ galaxies. However, this result should be interpreted with caution given the relatively low excitation temperature ($T_{\rm ex} = 15 \pm 3$~K) of HerBS-70E, for which the inferred carbon mass is sensitive. Nevertheless, even if the mass was overestimated by a factor of $\sim 2$, it would remain above the average in the literature. We also note that for HerBS-113, the inferred mass is integrated over at least four sources (Fig.~\ref{fig:morphology-spectra}).

\subsection{Physical conditions of the molecular gas}\label{sec:sleds}
To constrain the physical conditions of the molecular gas, we adopt the large velocity gradient (LVG) approach using the MCMC-based implementation of \texttt{RADEX} \citep{vandertak2007} that is presented in \citet{yang2017}. The model performs one-dimensional non-LTE radiative transfer calculations under the assumption of spherical symmetry with velocity gradients treated using the expanding sphere approximation. Within a Bayesian framework, the model constrains the physical parameters, including the molecular hydrogen density ($n_{\rm H_2}$), gas kinetic temperature ($T_{\rm kin}$), CO column density per unit velocity interval ($N_{\rm CO}/dv$), and apparent solid angle of the source ($\Omega_{\rm app}$).

\begin{figure*}[t!]
    \centering
    \includegraphics[width=\linewidth]{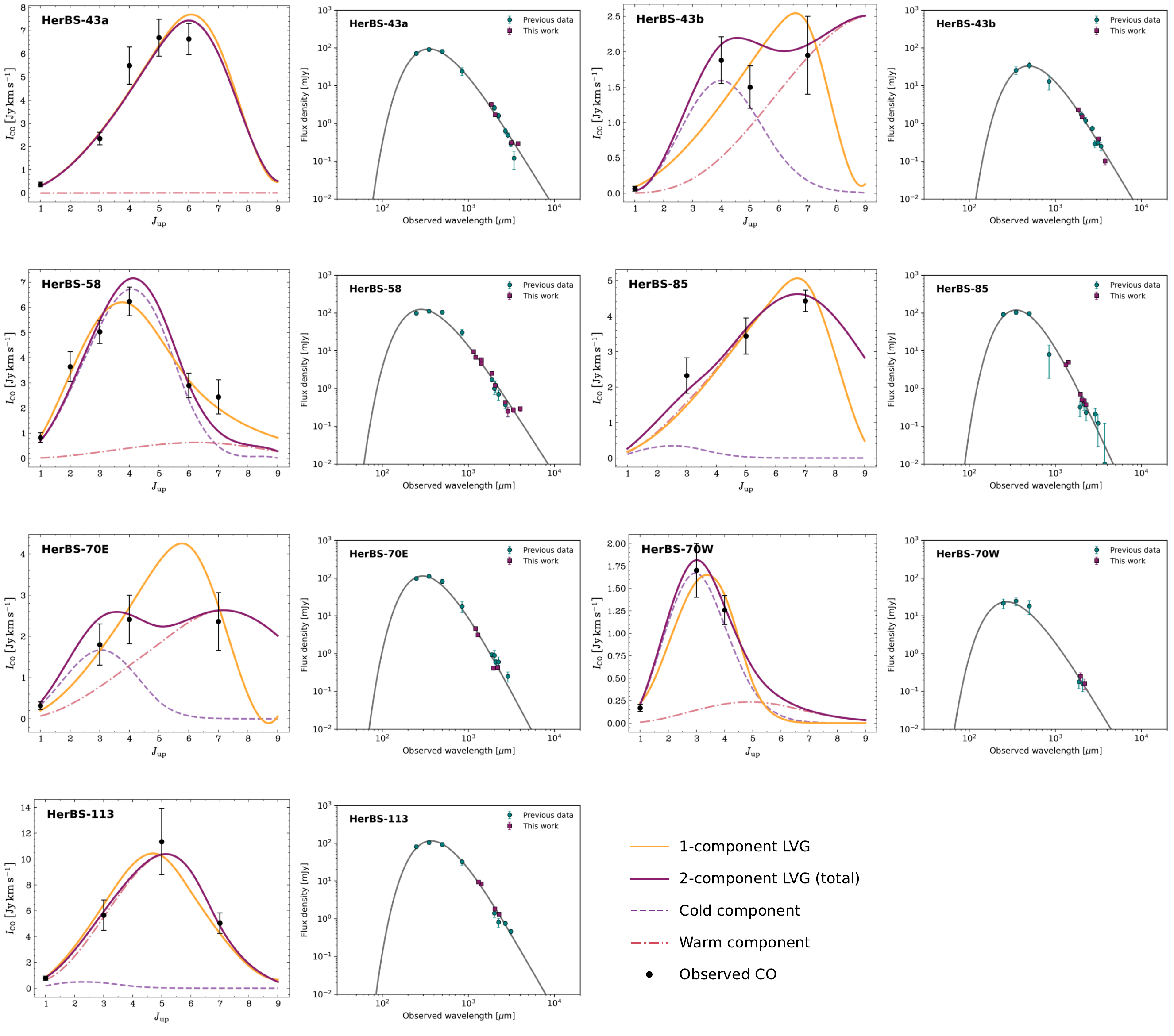}
    \caption{CO SLEDs (left panels) and dust SEDs (right panels) for our sample of seven sources. The observed CO line fluxes are shown in black points with their uncertainties. The best-fitting one- and two-component LVG models are shown in solid orange and purple curves, respectively. Individual cold and warm gas components of the two-component LVG are shown in dashed purple and dash-dotted red curves, respectively. The photometric measurements of the dust continuum are shown in purple squares for the new measurements and teal circles from previous measurements (see Sect.~\ref{sec:continuum-fluxes-data}), with their associated uncertainties. The solid gray curves represent the best-fit dust SED.}
    \label{fig:sleds}
\end{figure*}

The peak CO excitation varies across our sample, with SLEDs exhibiting peaks at mid-$J_{\rm up} =4$ (HerBS-58) and reaching at least $J_{\rm up} = 7$ in HerBS-85, showing a diversity of excitation conditions of the molecular gas  (Fig.~\ref{fig:sleds}). However, the limited coverage of CO transitions beyond $J_{\rm } > 7$ might not be sufficient to constrain the highly excited gas that could peak around $J_{\rm up} =8$ in high-$z$ DSFGs \citep{yang2017, canameras2018}. To investigate the range of physical conditions compatible with the observed CO emission, we therefore model the SLEDs using both single-component and two-component \texttt{RADEX} models. For the 1-component model, we chose flat priors for $\log n_{\rm H_2} = 2.0-5.5$, $\log N_{\rm CO} / dv = 15.5 - 18.5$, and a thermal pressure $P_{\rm th} \equiv n_{\rm H_2} \times T_{\rm kin} = 3.0 - 7.0$, following those used in \citet{stanley2023} and \citet{berta2023}. We deployed 200 walkers and 500 iterations after 100 burn-in iterations to ensure convergence. For the 2-component model, we retained the same bounds as adopted in \citet{yang2017}. This model also contains additional informative priors on the temperatures and sizes, ensuring that the low-ionization (cold) component's temperature is always lower than or equal to that of the high-ionization (warm) component, while the cold component must be at least as extended as the warm one. For the two-component model, we deploy 400 walkers and 1000 iterations following 100 iterations of burn-in phase.

The resulting best-fit CO SLEDs from the single- and two-component models are shown in Fig.~\ref{fig:sleds}, while the corresponding posterior distributions of $n_{\rm H_2}$, $T_{\rm kin}$, and $N_{\rm CO}/ \Delta \rm v$ are presented in Fig. \ref{fig:corner-plots}. A single component seems sufficient to describe the excitation conditions of the molecular gas of HerBS-43a, HerBS-58, HerBS-70W, and HerBS-113, where the CO gas peaks at $J_{\rm up} = 3 - 5$, while the introduction of a second component does not necessarily provide better constraints on the physical properties of the gas. This is also reflected by the broad posterior distributions of the warm component, particularly for HerBS-58 where a 2-component model yields a poorer fit to the observed data. The SLED of HerBS-70E remains tentative, where additional CO transitions are essential to constrain the peak. In other cases such as HerBS-43b and HerBS-85, a two component model is arguably a better fit to the observed CO transitions. We note that HerBS-85 has only three CO transitions and is missing the ground state CO(1--0) that anchors the SLED, which yields very poor constraints on the posterior distributions particularly for the 2-component method (see Fig. \ref{fig:corner-plots}).

The median results of $T_{\rm kin}$ and $n_{\rm H_2}$ and the corresponding $\pm 1\sigma$ uncertainties are summarized in Table~\ref{tab:physical-properties}. For the 1-component model, $n_{\rm H_2}$ is found to be in the range $10^{2.8} - 10^{4.9} \, \rm cm^{-3}$ and $T_{\rm kin}$ in the range $\sim 16 - 400 \, \rm K$, largely comparable to the findings of similar DSFGs modeled with a single-component LVG \citep{yang2017, stanley2023, berta2023}. The highest densities are found for HerBS-43b and HerBS-85 where their CO SLEDs continue to rise to $J_{\rm up} = 7$ without a well-constrained peak, suggesting the presence of a more highly excited molecular gas component. Five sources from the current sample, HerBS43 (a and b), HerBS-70 (E and W), and HerBS-113, were previously investigated in \citet{stanley2023} using the same 1-component LVG model. This provides an opportunity to assess the impact of additional CO transitions available in the present study, where the CO spectral coverage is extended to $J_{\rm up} = 6$ for HerBS-43a and to $J_{\rm up} = 7$ for HerBS-43b, HerBS-70E, and HerBS-113, while HerBS-70W remains sampled up to $J=4$\footnote{We note that in the new NOEMA observations, CO(4--3) was re-observed for HerBS-70W (see Table \ref{tab:observations-log}), yielding a $40\%$ lower line flux compared to the one estimated in \citet{neri2020}.}. We infer systematically lower kinetic temperatures and higher densities for all five sources compared to \citet{stanley2023}, highlighting the importance of obtaining high excitation line transitions to constrain the physical conditions of the molecular gas.

In the case of the 2-component model, we derive two sets of temperatures and densities, describing the low-excitation gas with a cooler temperature and the warmer and denser high-excitation gas as shown in Fig.~\ref{fig:sleds}. For the low-excitation component, the density ($n_{\rm H_2}^c$) ranges between $10^{2.6} - 10^{4.8} \, \rm cm^{-3}$, with large uncertainties, and the temperature ($T_{\rm kin}^c$) is in the range $20-32 \, \rm K$. For the high-excitation component, the density ($n_{\rm H_2}^w$), and temperature ($T_{\rm kin}^w $) are in the range $10^{3.2} - 10^{5.3} \, \rm cm^{-3}$ and $\sim 63-251 \, \rm K$, respectively. These values are in agreement with similar high-$z$ DSFGs employing the 2-component model \citep[e.g.,][]{yang2017, cox2025}. It is worth noting that the densities of the cold and warm gas are similar within uncertainties; however, the temperatures vary substantially. The temperatures of the cold component can be compared with the average dust temperatures ($T_{\rm dust} \sim 25- 30 \, \rm K$), while the warm component is significantly higher, but comparable to the 1-component $T_{\rm kin}$ of HerBS-58 and HerBS-113.

\subsection{Dust properties: Modified blackbody}\label{sec:mbb}
We fit the FIR-to-mm data using the single-temperature modified blackbody (MBB), adopting an optically thin approximation for simplicity, over the rest-frame wavelength range 50 to 1000~$\mu$m. The fitting is performed using the \texttt{emcee} \citep{emcee} python package, while accounting for the effects of the cosmic microwave background \citep[CMB;][]{da2013effect}. A correction for the dust masses is adopted as indicated by \citet{berta2016} when choosing tabulated values of the mass absorption coefficient $\kappa_\nu$ \citep[see][for the detailed fitting methodology]{ismail2023}. We also compute the far-infrared (FIR; $\rm 50 - 1000 \, \mu m$) luminosity, which is then converted to the total infrared (IR; $\rm 8 - 1000 \, \mu m$) luminosity by adopting a ratio of 0.7 between $L_{\rm FIR}$ and $L_{\rm IR}$ found in \citet{berta2013} for star-forming galaxies. The continuum dust properties derived from the MBB, namely the dust temperature $T_{\rm dust}$, dust emissivity index $\beta$, dust mass $M_{\rm dust}$, and infrared luminosities $L_{\rm FIR}$ and $L_{\rm IR}$, are summarized in Table \ref{tab:dust-properties}. These properties were previously computed in \citet{neri2020} and \citet{ismail2023}, using the optically thin MBB, finding comparable values for $T_{\rm dust}$ and $\beta$, except in the case of HerBS-58. We also find slight differences in the derived dust mass of HerBS-58, HerBS-113, and HerBS-70E. The new 1~mm data from NOEMA provide an additional anchor on the RJ slope, thereby improving the constraints on $\beta$, to which the inferred dust mass is sensitive. 

\begin{table}[]
\small
\renewcommand{\arraystretch}{1.2}
\caption{Continuum dust properties.}
\label{tab:dust-properties}
\setlength{\tabcolsep}{4pt}
\centering
\begin{tabular}{lccccc}
\toprule
\multicolumn{1}{c}{\multirow{2}{*}{Source}} &
\multicolumn{5}{c}{Single-temperature modified blackbody} \\
\cmidrule(lr){2-6}
\multicolumn{1}{c}{} &
\multicolumn{1}{c}{$\beta$} &
\multicolumn{1}{c}{\shortstack{$T_{\rm dust}$ \\ $[\rm{K}]$}} &
\multicolumn{1}{c}{\shortstack{$M_{\rm dust}$ \\ $[10^{9}\,M_\odot]$}} &
\multicolumn{1}{c}{\shortstack{$L_{\rm FIR}$ \\ $[10^{13}\,L_\odot]$}} &
\multicolumn{1}{c}{\shortstack{$L_{\rm IR}$ \\ $[10^{13}\,L_\odot]$}} \\
\midrule

HerBS-43a &
$1.6^{+0.2}_{-0.2}$ &
$40^{+7}_{-5}$ &
$3.7^{+0.7}_{-0.7}$ &
$1.9^{+0.4}_{-0.3}$ &
$2.7^{+0.5}_{-0.4}$ \\

HerBS-43b &
$1.9^{+0.3}_{-0.3}$ &
$31^{+7}_{-4}$ &
$4.1^{+0.9}_{-0.9}$ &
$1.0^{+0.2}_{-0.2}$ &
$1.4^{+0.3}_{-0.2}$ \\

HerBS-58 &
$1.6^{+0.2}_{-0.3}$ &
$34^{+11}_{-5}$ &
$4.8^{+1.1}_{-1.4}$ &
$1.2^{+0.6}_{-0.3}$ &
$1.7^{+0.7}_{-0.3}$ \\

HerBS-70E &
$2.4^{+0.3}_{-0.4}$ &
$30^{+7}_{-4}$ &
$2.7^{+0.5}_{-0.5}$ &
$1.3^{+0.4}_{-0.2}$ &
$1.9^{+0.5}_{-0.3}$ \\

HerBS-70W &
$1.8^{+0.7}_{-0.7}$ &
$37^{+27}_{-11}$ &
$0.5^{+0.2}_{-0.2}$ &
$0.3^{+0.1}_{-0.1}$ &
$0.4^{+0.1}_{-0.1}$ \\

HerBS-85 &
$3.0^{+0.4}_{-0.4}$ &
$26^{+5}_{-3}$ &
$2.9^{+0.5}_{-0.5}$ &
$1.8^{+0.4}_{-0.3}$ &
$2.6^{+0.6}_{-0.5}$ \\

HerBS-113 &
$2.0^{+0.2}_{-0.2}$ &
$30^{+3}_{-2}$ &
$7.5^{+0.7}_{-0.8}$ &
$1.8^{+0.2}_{-0.2}$ &
$2.5^{+0.3}_{-0.2}$ \\

\bottomrule
\end{tabular}
\vspace{0.2cm}
\parbox{\linewidth}{\footnotesize {\bf Notes.} $^\dagger$For HerBS-58, the dust mass and luminosities are not corrected for amplification. The other sources are unlensed (see Sect.~\ref{sec:source-morphology}).}
\end{table}

In this study, we focus on the dust temperatures, but it is worth to address briefly the dependence of the derived properties on the adopted SED fitting assumptions. Three sources, HerBS- 43 (a and b) and HerBS-70E, were modeled using the general form of the MBB and the measured solid angle in \citet{prajapati2026b}, yielding very comparable dust temperatures, suggesting that the dust is probably optically thin at $\lambda_{\rm rest} > 50 \, \mu$m. Nevertheless, the single temperature MBB has its limitations. The observed dust continuum arises from dust grains spanning a range of temperatures \citep[see][for a review]{galliano2018} and modeling such emission with a single-temperature MBB can bias the inferred $T_{\rm dust}$ towards higher values than those characteristic of the bulk of the dust mass \citep[e.g.,][]{sommovigo2025} while underestimating the emissivity index $\beta$. This may be particularly relevant for HerBS-43a and HerBS-85, for which the RJ slopes, at $\nu_{\rm obs} < 300$~GHz, appear more consistent with higher $\beta$ values than those inferred from fitting their full SEDs \citep[see also][]{bendo2025}. The emissivity indices for these sources should therefore be interpreted with caution.

\section{Discussion}\label{sec:discussion}
In this section, we discuss the results derived in the previous section placing them in a more general context by comparing the gas excitation and thermal conditions estimated from the different tracers CO, [C{\tiny I}], and dust (Sect.~\ref{sec:excitation_thermal}), relating the [C{\tiny I}] and CO luminosities and their role in tracing the gas (Sect.~\ref{sec:CO-CI_relationship}), and exploring the ISM conditions using various line ratios (Sect.\ref{sec:ISM-diagnostics}).

\begin{figure}[t!]
    \centering
    \includegraphics[width=0.85\linewidth]{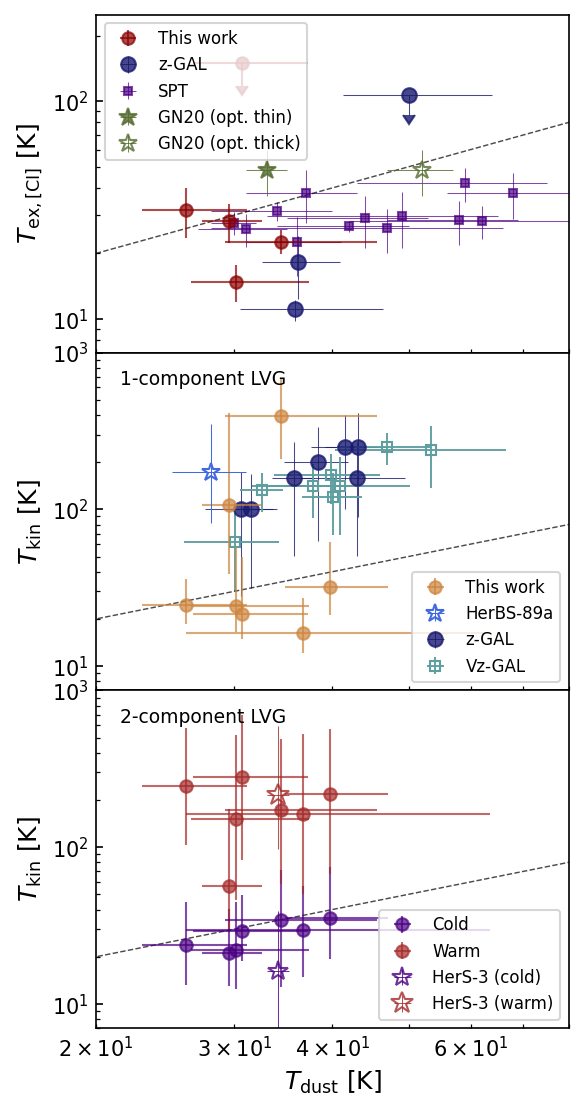}
    \caption{Comparison of the derived ISM temperatures. \textit{Top:} $T_{\rm ex}$ is compared to the dust temperatures. \textit{Center:} $T_{\rm kin}$ derived from the 1-component LVG model is compared to the dust temperatures. \textit{Bottom:} $T_{\rm kin}$ derived from the 2-component LVG model, cold (purple) and warm (brown), are compared to the dust temperatures. Over-plotted are samples from the literature, including: $z$-GAL sources \citep{berta2023} shown in blue circles, SPT-selected DSFGs \citep{gururajan2023} in purple squares, GN20 \citep{cortzen2020} shown in filled (optically thin MBB) and hollow (optically thick MBB) green stars, V$z$-GAL sources \citep{prajapati2026b} are shown in teal squares, HerBS-89a \citep{berta2021} in light blue star, and HerS-3 \citep{cox2025} in purple (cold) and brown (warm) stars. The dashed black lines denote the identity line.}
    \label{fig:ISM-temperatures}
\end{figure}

\subsection{Gas excitation and thermal conditions}\label{sec:excitation_thermal}
In Fig.~\ref{fig:ISM-temperatures}, we plot the dust temperatures ($T_{\rm dust}$) against the excitation temperatures derived from [C{\tiny I}] ($T_{\rm ex, [C{\tiny I}]}$), and the LVG-derived kinetic temperatures ($T_{\rm kin}$). As shown in the top panel, the [C{\tiny I}] excitation temperatures are generally lower than those of the dust continuum, a trend also observed for sources drawn from the same parent $z$-GAL sample \citep{berta2023}. For comparison, we also include the SPT-selected DSFGs \citep{gururajan2023}, comprising sources at $z\sim 2-5$ observed in both [C{\small I}] transitions with ALMA and the $z$=4.05 starburst GN20 \citep{cortzen2020}. The larger differences between $T_{\rm ex}$ and $T_{\rm dust}$ observed for the SPT-selected sources also arise from the adoption of an optically thick MBB model \citep{reuter2020}, highlighting the sensitivity of such comparisons to the adopted optical depth assumptions in dust modeling, which can also be seen for GN20.

In the middle and lower panels of Fig.~\ref{fig:ISM-temperatures}, the kinetic temperatures are shown and compared to the results of \citet{berta2021}, \citet{berta2023}, and \citet{cox2025} where the same LVG model was adopted, and to those of \citet{prajapati2026b} who employed a 50-density component turbulent ISM model (TUNER), simultaneously modeling the CO emission lines and the dust continuum arising from a common molecular gas distribution. The kinetic temperatures inferred from the single-component LVG model exhibit a considerably larger range than the derived dust temperatures, with particularly high temperatures inferred for HerBS-58 and HerBS-113, broadly consistent with the findings of \citet{berta2021}, \citet{berta2023} and \citet{prajapati2026b}. In contrast, for HerBS-43a and HerBS-70W $T_{\rm kin}$ is lower than the dust temperature; however, their CO SLEDs are poorly constrained (see Sect. \ref{sec:sleds}). When considering the two-component LVG models (bottom panel), a more systematic trend emerges where the kinetic temperatures of the cold gas component are comparable to the dust temperatures, whereas those of the warm gas are systematically higher, similar to the findings in the literature \citep[e.g., HerS-3;][]{cox2025}.

\begin{figure}[t!]
    \centering
    \includegraphics[width=0.95\linewidth]{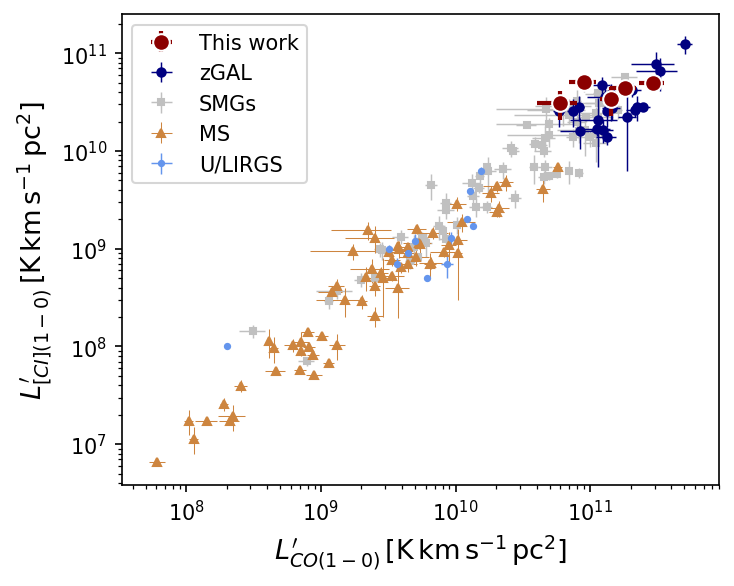}
    \caption{Relationship between observed [C{\tiny I}](1--0) and CO(1--0) luminosities for our sample of DSFGs shown in red circles. For comparison, we over-plot $z$-GAL \citep{cox2023, prajapati2026a} sources in navy circles, $z\sim 2-6$ SMGs \citep{dunnne2022, frias-castillo2025} in grey circles, $z=0.35 - 1$ MS galaxies \citep{dunnne2022} in orange triangles, and local U/LIRGS \citep{montoya2023} in light blue circles.}
    \label{fig:gas-masses}
\end{figure}

The comparison of the three temperature diagnostics, however, requires further considerations. In particular, the [C{\tiny I}] excitation has been shown to be subthermally excited over the bulk of the molecular ISM \citep[e.g.,][]{Papadopoulos2022}, and the LTE assumption in deriving $T_{\rm ex, [C{\tiny I}]}$ may not always hold. This may particularly be the case for HerBS-58 and HerBS-113, whose CO SLEDs are well described by a single gas component, yielding relatively low gas densities ($n_{\rm H_2} \sim 10^{2.5} - 10^{2.8} \, \rm cm^{-3}$). Assuming that CO and [C{\tiny I}] probe broadly the same molecular gas reservoir, these densities favor subthermal excitation of the [C{\tiny I}] gas while also limiting the efficiency of collisional exchange of energy between dust and gas \citep{glover2015}. This could explain the higher kinetic temperatures compared to their dust and in the case of HerBS-58 the lower $T_{\rm ex}$ compared to its $T_{\rm dust}$. In the case of HerBS-113, where $T_{\rm dust} \sim T_{\rm ex}$, this result should not be over-interpreted, since these temperatures represent the integrated values over at least four sources (see Fig.~\ref{fig:morphology-spectra}).

In contrast, for HerBS-70E, the relatively high gas density inferred from the single component LVG mode would favor thermalization of the [C{\tiny I}] transition, yet $T_{\rm ex} < T_{\rm dust}$. This may suggest that the emission of [C{\tiny I}] originates from a colder and/or less dense molecular gas than that traced by CO. However, given the presence of an AGN in HerBS-70E \citep[see][for further details]{stanley2023, bakx2024a}, radiative heating of the dust in the vicinity of the AGN may contribute to the emergent thermal emission, biasing $T_{\rm dust}$ towards warmer temperatures rather than reflecting the temperature traced by the bulk of the dust mass.

For HerBS-43b and HerBS-85, whose SLEDs are best described with a two-component LVG model similar to HerS-3 \citep{cox2025}, their cold component $T_{\rm kin}$ is comparable to their dust temperatures and, in the case of HerBS-85, $T_{\rm ex}$ is also comparable to the latter two. The warm CO-emitting gas, however, may be subject to additional heating mechanisms that could explain the line fluxes of the high-excitation component. Such heating could potentially be associated with AGN activity in the case of HerBS-85. For HerBS-43b, where there is no evidence of an AGN, the elevated gas excitation may instead be driven by processes associated with cosmic-ray heating, intense star formation, and heating through turbulent dissipation and shocks \citep[see also][]{berman2022, harrington2025}.

\begin{figure*}[t!]
    \centering
    \includegraphics[width=0.8\linewidth]{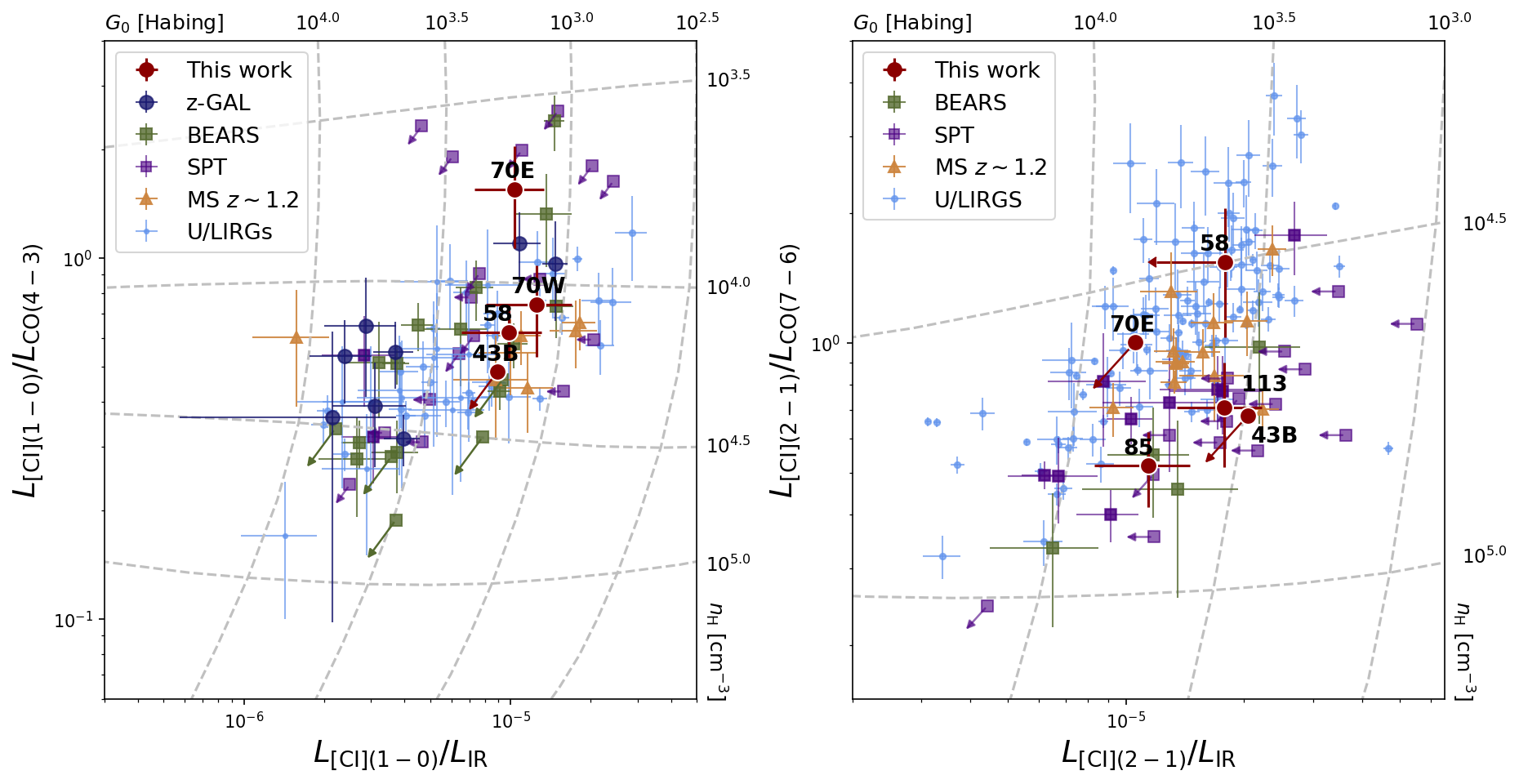}
    \caption{Diagnostic diagrams comparing the observed luminosity ratios with PDR model predictions. \textit{Left panel:} Ratio of [C{\tiny I}](1--0) to CO(4--3) versus [C{\tiny I}]($1-0$) to IR luminosity of four sources from our sample shown in dark red. \textit{Right panel:} Ratio of [C{\tiny I}](2--1) to CO(7--6) versus [C{\tiny I}](2--1) to IR luminosity of five sources from our sample shown in dark red. The iso-contours of the predicted PDR models of \citet{kaufman2006} are over-plotted in both panels as dashed grey lines, showing the radiation field $G_0$ [Habing] and the hydrogen density $n_{\rm H} \ [\rm cm^{-3}]$. Reference samples include DSFGs from the $z$-GAL sample at $z = 2-3$ \citep{cox2023, berta2023} in blue circles and from the BEARS sample at $z=1.4-4.6$ \citep{urquhart2022, hagimoto2023} in green squares, SPT sources at $z\sim3$ \citep{gururajan2023} in purple squares, main-sequence galaxies at $z\sim1.2$ \citep{valentino2020b} in orange triangles, and local U/LIRGs \citep{Lu2017, michiyama2021} in light blue points. Upper limits are shown with the sample's respective symbol and color with an arrow.}
    \label{fig:pdr-regions}
\end{figure*}

\subsection{[C{\tiny I}] as a molecular gas tracer}\label{sec:CO-CI_relationship}
Figure~\ref{fig:gas-masses} compares the [C{\tiny I}](1--0) and CO(1--0) luminosities, as these two quantities have been shown to correlate linearly together in local and high-redshift galaxies across different environments \citep[e.g.,][]{jiao2017, valentino2020, dunne2021, dunnne2022, frias-castillo2025, prajapati2026a}, establishing [C{\tiny I}] as an alternative molecular gas mass tracer. The CO(1--0) luminosities of our sample were  derived in \citet{stanley2023}, with the exception of HerBS-85, for which no CO(1--0) follow-up observation is available. We include samples from the literature for comparison, namely, $z$-GAL sources whose [C{\tiny I}](1--0) luminosities were measured by \citet{cox2023} and CO(1--0) luminosities by \citet{prajapati2026a}, a compilation from \citet{dunnne2022}, which includes $z = 0.35 - 1$ MS galaxies and $z=2-6$ SMGs, a sample of $z=4-6$ unlensed SMGs from \citet{frias-castillo2025}, and a sample of local U/LIRGs from \citet{montoya2023}. Our galaxies populate the higher end of the $L^\prime_{\rm [C{\tiny I}](1-0)} - L^\prime_{\rm CO(1-0)}$ relationship along with the parent sample of $z$-GAL sources, reaching luminosities of $\sim 10^{11} \, \rm K \, km \, s^{-1} \, pc^2$ along both axes. 

We find a ratio $R = L^\prime_{\rm [C{\tiny I}](1-0)} / L^\prime_{\rm CO(1-0)}$ of 0.25 with a scatter of 0.19 dex. Including $z$-GAL sources yields a slightly lower ratio of $R=0.20$, with the same scatter \citep[see also discussion in][]{prajapati2026a}. These values are consistent with those reported in \citet{dunnne2022}, where they found $R = 0.20$ and $R=0.31$ for $z<3$ and $z>3$ SMGs, respectively. Similarly, the \citet{frias-castillo2025} sample exhibits a ratio $R=0.29$. Under conversion factors derived in \citet{dunnne2022}, $\alpha_{\rm CO} = 4.0$ and $\alpha_{\rm [C{\tiny I}]} =17.0$ $(\rm K \, km \, s^{-1} \, pc^{-2})^{-1}$, the observed luminosity ratio of $R=0.25$ implies comparable molecular gas masses from the two tracers to within $6\%$ -- and to within $15\%$ for $R=0.20$ -- for the entire $z$-GAL sample. However, this agreement depends on the adopted conversion factors, particularly $\alpha_{\rm [C{\tiny I}]}$, which are sensitive to the abundance and excitation conditions of neutral carbon.

\subsection{ISM diagnostics using line ratios}\label{sec:ISM-diagnostics}
We further investigated the physical conditions of the ISM in our sample using the line ratios between CO, [C{\tiny I}], and dust luminosities. In Fig.~\ref{fig:pdr-regions}, we plot $L_{\rm [C{\tiny I}](1-0)}/L_{\rm CO(4-3)}$ versus $L_{\rm [C{\tiny I}](1-0)}/L_{\rm IR}$ in the left panel and $L_{\rm [C{\tiny I}](2-1)}/L_{\rm CO(7-6)}$ versus $L_{\rm [C{\tiny I}](2-1)}/L_{\rm IR}$ in the right panel\footnote{We assume there is no differential magnification for HerB-58, while the other sources show no evidence of gravitational lensing (Sect.~\ref{sec:source-morphology}).}. These particular CO and [C{\tiny I}] lines are chosen for both physical and observational reasons, as they probe molecular gas with different excitation requirements and have close spectral proximity, allowing them to be observed simultaneously within the same frequency setup at these redshifts. Therefore, these line combinations have been commonly used in previous studies of the physical conditions of the ISM. Additionally, we use the \texttt{PDRToolbox}\footnote{\href{https://dustem.astro.umd.edu/}{https://dustem.astro.umd.edu/}} \citep{kaufman2006, pound2023wolfire}, a 1D model of photo-dissociation regions (PDRs) that allows investigating the differences in its conditions. We overlay the theoretical iso-contours predicted by these models in the line-ratio diagrams, parameterized by the gas density ($n_{\rm H}$) and incident far-UV radiation field \citep[$G_0 = 1.6\times 10^{-3} \, \rm erg \ cm^{-2} s^{-1}$, ][]{habing1968}. Within this framework $L_{\rm [C{\tiny I}]}/L_{\rm CO}$ acts as a proxy for the density of the ISM, tracing the extended [C{\tiny I}] gas and the dense mid- or high-J CO molecular gas. Similarly, the $L_{\rm [C{\tiny I}]}/L_{\rm IR}$ ratio is sensitive to the radiation field, as the IR luminosity traces the energy reprocessed by dust, predominantly associated with star-formation, while [C{\tiny I}] is a proxy to the gas mass. Together, these ratios allow us to investigate the density and radiation field strength across our sample. We note that we do not attempt to infer absolute values of $n_{\rm H}$ and $G_0$ from the model grids but instead use them as a framework to compare the relative positions of our sources with those of other galaxy samples. 

In the $L_{\rm [C{\tiny I}](1-0)}/L_{\rm CO(4-3)} - L_{\rm [C{\tiny I}](1-0)}/L_{\rm IR}$ plane, HerBS-58 and HerBS-70E, for which both ratios are measured at $>3\sigma$, overlap with similar sources from the $z$-GAL \citep{cox2023, berta2023} and BEARS \citep{urquhart2022, hagimoto2023} samples, as well as main-sequence galaxies at $z\sim1.2$ \citep{valentino2020} and local U/LIRGs \citep{Lu2017, michiyama2021}. HerBS-70E exhibits a relatively larger $L_{\rm [C{\tiny I}](1-0)}/L_{\rm CO(4-3)}$ ratio compared to $z\sim1.2$ MS galaxies and U/LIRGs; however, the [C{\tiny I}](1--0) emission was obtained from a short observation in the Pilot Program and suffers from low S/N, introducing considerable uncertainty in the measured line flux. 

In the $L_{\rm [C{\tiny I}](2-1)}/L_{\rm CO(7-6)} - L_{\rm [C{\tiny I}](2-1)}/L_{\rm IR}$ plane, HerBS-85 and HerBS-113 with ratios $>3\sigma$ occupy the lower end of the distribution relative to main-sequence galaxies and local U/LIRGs, but they overlap with DSFGs from the BEARS \citep{hagimoto2023} and SPT \citep{gururajan2023} samples. For HerBS-85, the relatively low $L_{\rm [C{\tiny I}](2-1)}/L_{\rm CO(7-6)}$ ratio is consistent with its highly excited CO SLED (Fig.~\ref{fig:sleds}), which peaks at $J_{\rm up} \geq 7$, suggesting a substantial contribution from highly excited molecular gas. In contrast, the CO SLED of HerBS-113 peaks at $J_{\rm up} =5$, indicating that its similarly low line ratio does not necessarily reflect the same excitation conditions as those of HerBS-85. HerBS-58, on the other hand, exhibits a $L_{\rm [C{\tiny I}](2-1)}/L_{\rm CO(7-6)}$ ratio comparable to those of MS galaxies and U/LIRGs.  

\section{Summary and Conclusions}\label{section:conclusion}
We report the results of a Pilot Project to investigate the molecular gas properties and physical conditions of seven DSFGs selected from the $z$-GAL survey. The new NOEMA observations targeted the two [C{\tiny I}] fine-structure emission lines, [C{\tiny I}](1--0) and (2--1), along with the neighboring CO(4--3) and CO(7--6) transitions. Additional follow-up observations of selected CO transitions were obtained to improve sensitivity and spectral coverage, particularly for HerBS-58 and HerBS-85, where discrepancies between [C{\small I}] and CO line profiles were previously identified. Combined with previously available NOEMA measurements, the final data set covers CO transitions from $J_{\rm up} = 1$ to 7, with both [C{\tiny I}] transitions observed in five of the seven galaxies. We complement these line measurements with dust continuum observations across three NOEMA bands, together with high angular resolution continuum imaging from ALMA Band 7. The main conclusions of this paper are as follows: 

\begin{itemize}
    \item The higher-angular resolution ($\sim 0.1''$) ALMA band 7 continuum imaging and NOEMA 1-mm continuum maps reveal a diversity of morphologies across the sample, ranging from relatively compact (HerBS-43a \& b) or elongated (HerBS-70E) structures, to more complex (HerBS-58 and HerBS-85) and multi-component (HerBS-113) systems. 

    \item Using the two [C{\tiny I}] line transitions, we derive the excitation temperature ($T_{\rm ex}$) for three sources in our sample, with $T_{\rm ex}$ ranging from $15 \pm 3$ to $32 \pm 9$~K, consistent with typically reported values for DSFGs. These results were also used to estimate the atomic carbon gas masses from the ground state transition, [C{\tiny I}](1--0), yielding a range of $(3.5 \pm 0.9)$ to $(8.0 \pm 2.2) \times 10^7 \, M_\odot$. Our derived [C{\tiny I}] gas masses lie toward the higher end of the range found in other DSFGs, suggesting substantial reservoirs of neutral atomic carbon in the case of unlensed sources. 

    \item We modeled the CO SLEDs using a LVG model to investigate the physical conditions of the molecular gas. The CO SLEDs reveal a diversity of excitation conditions. For the single-component model, we derive molecular gas densities that span $\log(n_{\rm H_2}/{\rm cm^{-3}}) \sim 2.8 - 4.9$ and kinetic temperatures that vary in the range of $\sim 16-400$~K. While a single component appears sufficient to describe the CO excitation in HerBS-58 and HerBS-113, a two-component model provides a better description of the observed CO excitation in HerBS-43b and HerBS-85. The two-component model yields a similar range of gas densities for both cold and warm components to that of the single-component, cold kinetic temperatures of $\sim 20-30$~K, and warm kinetic temperatures of $63 - 251$~K. 

    \item The comparison between [C{\tiny I}] excitation temperatures, CO-derived kinetic temperatures, and dust temperatures reveals different thermal conditions across the ISM of these DSFGs. The kinetic temperatures inferred from the single-component LVG models span a considerably wider range than the dust temperatures ($T_{\rm dust} \sim 30-60$~K). For sources best described by the two-component LVG model, the kinetic temperatures of the cold gas are comparable to the dust temperatures, while those of the warm gas are generally higher. On the other hand, the [C{\tiny I}] excitation temperatures are generally lower than the dust temperatures. These differences may reflect the distinct ISM components and excitation conditions probed by each tracer, including subthermal excitation of [C{\tiny I}], inefficient thermal coupling between gas and dust, and additional heating mechanisms affecting the warm molecular gas.  

    \item The relation between [C{\tiny I}](1--0) and CO(1--0) is found to be consistent with similar samples of $z>2$ galaxies and extends to the higher end of luminosities in the literature. We derive a mean luminosity ratio of $L'_{\rm [C{\tiny I}](1-0)} / L'_{\rm CO(1-0)} = 0.25$ with a scatter of 0.19~dex for our small sample. Including sources from the $z$-GAL sample, where CO(1--0) and [C{\tiny I}] have been measured, yields a lower ratio of 0.20, with the same scatter. These ratios are consistent with those found for $z>2$ DSFGs, yielding an agreement of $6 - 15 \%$ in the molecular gas masses derived from both tracers, assuming the conversion factors from \citet{dunnne2022}. 

    \item We investigate the ISM conditions in the context of PDR models using the [C{\tiny I}]-to-CO and [C{\tiny I}]-to-IR luminosity ratios, providing qualitative constraints on the gas density and radiation field. Our sources broadly occupy regions of the diagnostic diagrams similar to other $z>2$ DSFGs, as well as local U/LIRGs and main-sequence galaxies, suggesting comparable ISM conditions. HerBS-85 and HerBS-113 lie toward the lower end of the $L'_{\rm [C{\tiny I}](2-1)}/L'_{\rm CO(7-6)}$ compared to main-sequence galaxies and local U/LIRGs, but remain consistent with DSFGs. 
\end{itemize}

The results of this study highlight the value of combining CO, [C{\tiny I}], and dust continuum observations to investigate the molecular gas properties and physical conditions of high-redshift DSFGs. A larger observational program using NOEMA, targeting [C{\tiny I}](1--0) eission in $\sim 50$ $z$-GAL-selected sources with available CO(1--0) measurements, is currently ongoing, which will allow these results to be extended to a more statistically representative sample (Prajapati et al., in prep.). Furthermore, higher angular resolution spectral imaging of both CO and [C{\tiny I}] transitions will be essential to disentangle the complex morphologies and kinematics of individual sources, particularly in systems exhibiting multiple components, and to further investigate the nature of DSFGs through detailed studies of their cold ISM components. Further insights into the cold ISM will also be gained from observations of the [C{\tiny II}] $158\, \mu$m fine-structure line, one of the strongest emission lines in the far-IR that has been shown to be co-spatial with the $\rm H_2$ gas reservoir \citep{accard2026} in Milky Way-like simulations. Comparing CO, [C{\tiny I}], and [C{\tiny II}] in a large sample of high-$z$ DSFGs will provide the foundation to explore the carbon budget and its variations in galaxies in the early universe. 

\begin{acknowledgements}
This work is based on observations carried out under project numbers W20CW, E24AM, and W25DC with the IRAM NOEMA Interferometer. IRAM is supported by INSU/CNRS (France), MPG (Germany) and IGN (Spain). The authors are also grateful to the IRAM director for approving the DDT proposal that enabled to complete this study. This work benefited from the support of the project Z-GAL ANR-AAPG2019 of the French National Research Agency (ANR). DI is grateful to Alfred Gulum for being a constant across cosmic time. 
\end{acknowledgements}

\bibliographystyle{aa}
\bibliography{bibliography}

\begin{appendix}

\onecolumn
\section{Optical counterparts}\label{app:optical-images}
\begin{figure}[h]
    \centering
    \includegraphics[width=\linewidth]{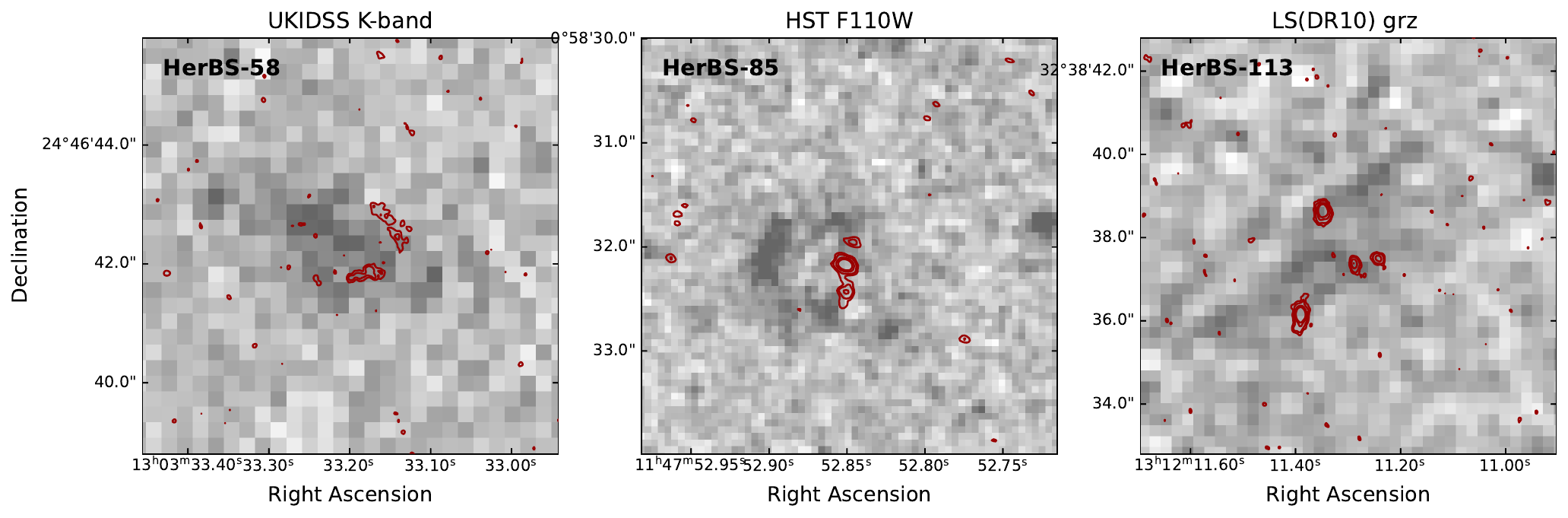}
    \caption{Optical and near-IR images of HerBS-58 (left), HerBS-85 (middle), and HerBS-113 (right), overlaid with the ALMA Band 7 dust continuum emission in red contours. The background images correspond to the UKIDSS K-band, the {\it HST} F110W band, and the stacked {\it g-r-z} bands from the DESI Legacy Imaging Surveys (DR10), respectively. }
    \label{fig:optical-overlay}
\end{figure}

In Fig~\ref{fig:optical-overlay}, we show images of the optical and near-IR emission in the fields of HerBS-58, HerBS-85, and HerBS-113. 
In the case of HerBS-58, the UKIDSS \citep{Lawrence2007} K-band data\footnote{Retrieved from the WFCAM Science Archive \citep{Hambly2008}, \url{http://wsa.roe.ac.uk}} reveal an elongated red galaxy \citep[$K = 19.57\pm 0.10$ AB mag measured through a $2''$ diameter aperture][]{Hambly2008,Hewett2006} located in between the three main features of HerBS-58 seen in the sub-millimeter dust continuum and consistent with a lensing morphology. The same red galaxy is also visible in LS data\footnote{Data Release 10, retrieved from \url{https://www.legacysurvey.org}.} \citep{Dey2019} with magnitudes between $g = 24.98 \pm 0.47$ AB mag and $z = 21.52 \pm 0.07$ AB mag.
In the case of HerBS-85, there is no direct optical or near-infrared counterpart at the ALMA position. The \textit{HST} F110W data \citep[][]{Borsato2024} reveal faint features, mostly to the east of the ALMA Band 7 dust continuum, that appear as extended and clumpy emission around the sub-millimeter source. However, they do not seem to indicate a lensing system, and could be the unobscured counterparts of HerBS-85; future photometric or spectroscopic redshift measurements are needed to confirm this possibility. By taking $2''$ diameter aperture photometry around the ALMA peak, we derive a magnitude of $F110W = 23.92 \pm 0.12$ AB mag. 
Finally, HerBS-113 shows in the stacked {\it g-r-z} bands of the DESI Legacy Imaging Surveys (DR10) an extended \citep[Tractor effective radius $\simeq3.3''$][]{Lang2016,Dey2019}, patchy, low significance emission in the bluer bands, that is distributed around the four sub-millimeter sources in the field. The morphology of the system argues against strong lensing with the optical emission possibly belonging to the rest-frame, near-UV counterpart of HerBS-113. Here, too, future dedicated measurements should be performed to confirm the redshift of this weak optical emission.

\vspace{10cm}
\section{Individual components of HerBS-113}
\begin{figure*}[h!]
    \centering
    \includegraphics[width=0.9\linewidth]{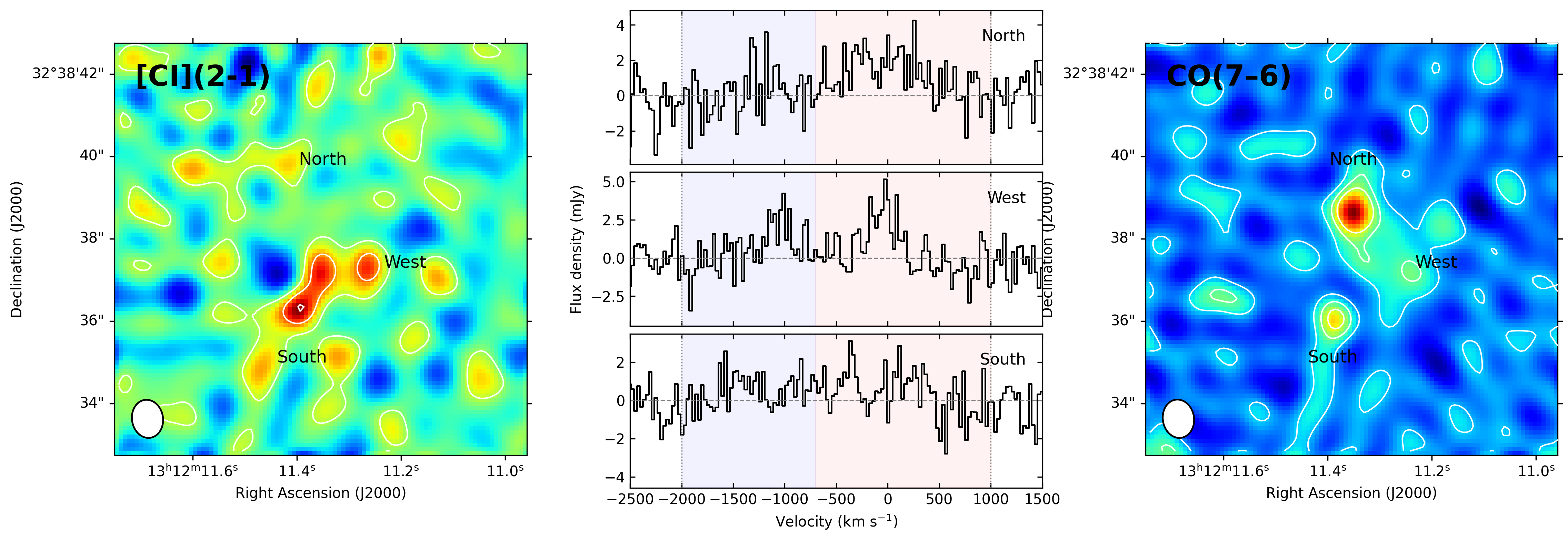}
    \caption{Integrated line maps of [C{\tiny I}](2--1) (left) and CO(7--6) (right) of HerBS-113. The white contours correspond to the 1, 3, and 5$\sigma$ ($\sigma$ being the rms of the corresponding map), and the synthesized beam is shown in the bottom-left corner of each map. Middle: spectra extracted from the individual components centered at the CO(7--6) line transition. The blue and red shaded regions indicate the velocity intervals used to create the [C{\tiny I}](2--1) and CO(7--6) integrated line maps, respectively. The vertical dotted lines indicate the velocity range ($-2000$ to $+1000$~km~s$^{-1}$) over which the two lines were fitted in the combined spectrum (see Fig.~\ref{fig:morphology-spectra}). }
    \label{fig:HerBS-113-sep-components}
\end{figure*}

Given the unlensed nature of HerBS-113 (see Sect.~\ref{sec:source-morphology} and Appendix~\ref{app:optical-images}) and the spatial resolution achieved with NOEMA, we provide a closer view of its three spectral components in Fig.~\ref{fig:HerBS-113-sep-components}. The spectra extracted towards each component exhibit distinct line profiles but span similar velocity ranges, indicating that the three components are at similar redshifts.

\twocolumn
\section{Continuum flux densities}\label{app:cont-fluxes}
Here we provide the continuum flux densities extracted from the three NOEMA programs (W20CW, E24AM, and W25DC) for each source. 

\begin{table}[!htbp]
\renewcommand{\arraystretch}{1.4}
\caption{Observed continuum flux densities.}
\label{tab:cont-fluxes}
\centering
\begin{tabular}{lcc}
\hline\hline
Source & $\nu_{\rm obs}$ & $S_\nu$ \\
       & (GHz) & (mJy) \\
\hline
HerBS-43a & 78.8 & $0.29 \pm 0.02$ \\
          & 94.6 & $0.31 \pm 0.02$ \\
          & 145.8 & $1.7 \pm 0.05$ \\
          & 161.3 & $3.2 \pm 0.05$ \\
          
\hline
HerBS-43b & 78.8  & $0.1 \pm 0.02$ \\
          & 94.3  & $0.39 \pm 0.02$ \\
          & 145.8 & $1.5 \pm 0.05$ \\
          & 161.3 & $2.3 \pm 0.05$ \\
\hline
HerBS-58  & 74.3  & $0.29 \pm 0.04$ \\
          & 89.7  & $0.27 \pm 0.04$ \\
          & 103.7 & $0.25 \pm 0.07$ \\
          & 111.5 & $0.43 \pm 0.03$ \\
          & 145.8 & $1.2  \pm 0.04$ \\
          & 159.6 & $2.5  \pm 0.08$ \\
          & 210.3 & $4.6  \pm 0.06$ \\
          & 210.3 & $5.8  \pm 0.06$ \\
          & 244.8 & $6.67 \pm 0.07$ \\
          & 260.0 & $9.5  \pm 0.08$ \\
\hline
HerBS-70E & 136.3 & $0.43 \pm 0.05$ \\
          & 151.8 & $0.41 \pm 0.05$ \\
          & 230.8 & $3.1 \pm 0.06$ \\
          & 246.3 & $4.6 \pm 0.07$ \\
\hline 
HerBS-70W & 136.3  & $0.16 \pm 0.05$ \\
          & 151.8  & $0.25 \pm 0.05$ \\
\hline 
HerBS-85  & 130.9  & $0.37 \pm 0.04$ \\
          & 137.3  & $0.47 \pm 0.07$ \\
          & 146.4 & $0.5 \pm 0.04$ \\
          & 152.8 & $0.7 \pm 0.08$ \\
          & 209.8 & $4.9  \pm 0.05$ \\
          & 225.3 & $4.2  \pm 0.04$ \\
\hline
HerBS-113 & 130.9  & $1.3 \pm 0.03$ \\
          & 146.4  & $1.8 \pm 0.03$ \\
          & 211.8 & $8.4 \pm 0.07$ \\
          & 227.3 & $9.4 \pm 0.07$ \\
\hline 
\end{tabular}
\end{table}

\onecolumn
\section{CO SLEDs: Corner plots}\label{app:corner-plots}
In Fig. \ref{fig:corner-plots}, we present the corner plots of the posterior probability distributions obtained for the one- and two-component LVG models for all sources in our sample. 

\begin{figure*}[h!]
    \centering
    \includegraphics[width=\linewidth]{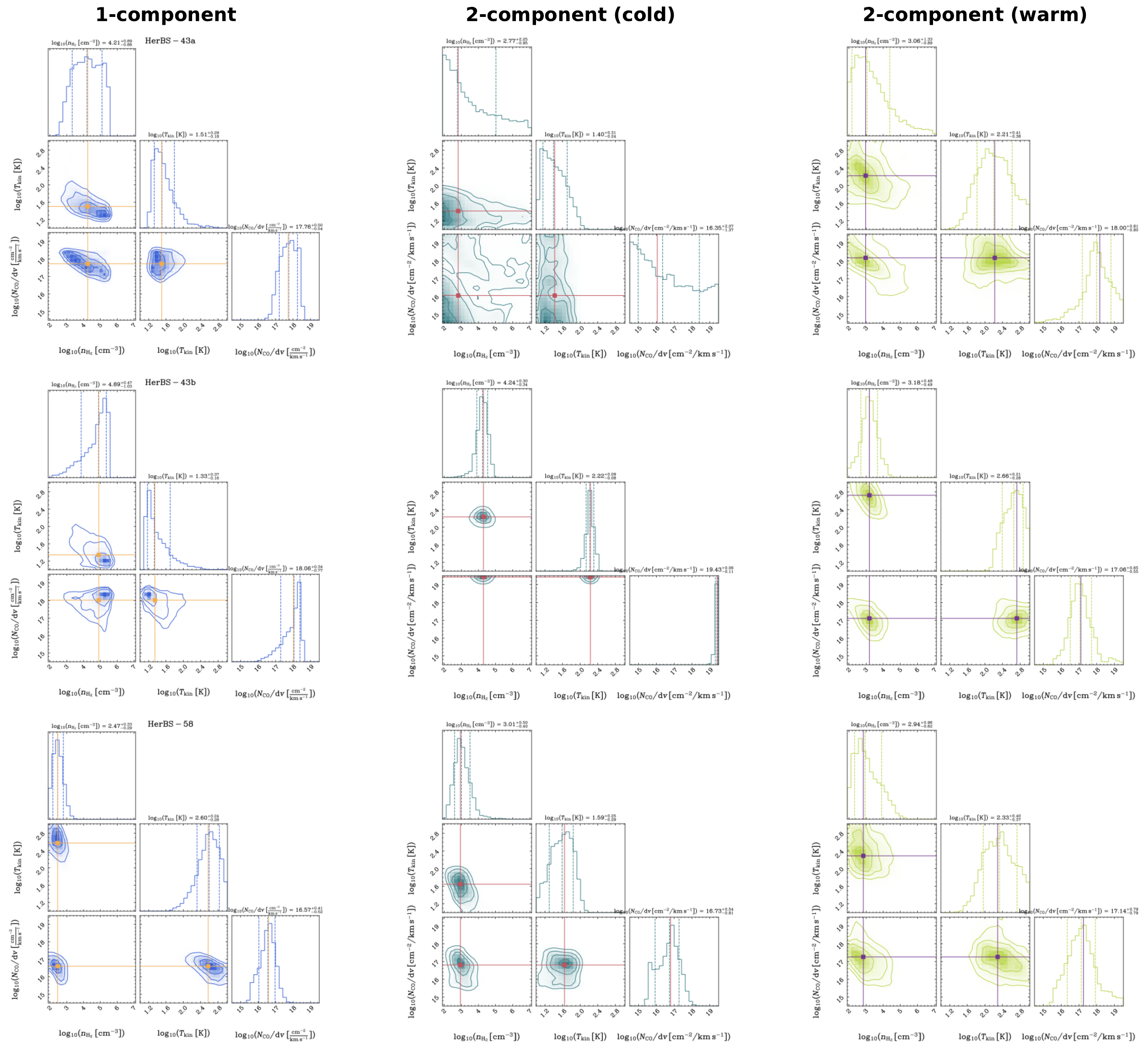}
    \caption{Posterior probability distributions of the molecular gas density $n_{\rm H_2}$, kinetic temperature $T_{\rm kin}$, and the CO column density per unit velocity $N_{\rm CO} / \Delta \rm v$, derived from the LVG modeling of the CO SLEDs in Sect.~\ref{sec:sleds}, showing the results of the 1-component model (left) and the cold (middle) and warm (right) components of the 2-component model. Dashed vertical lines represent the 16th, 50th, and 84th percentiles of the distributions, while the solid lines indicate the maximum posterior solution. The contours are in steps of 0.5$\sigma$. }
    \label{fig:corner-plots}
\end{figure*}

\begin{figure*}[h!]
    \ContinuedFloat
    \centering
    \includegraphics[width=\linewidth]{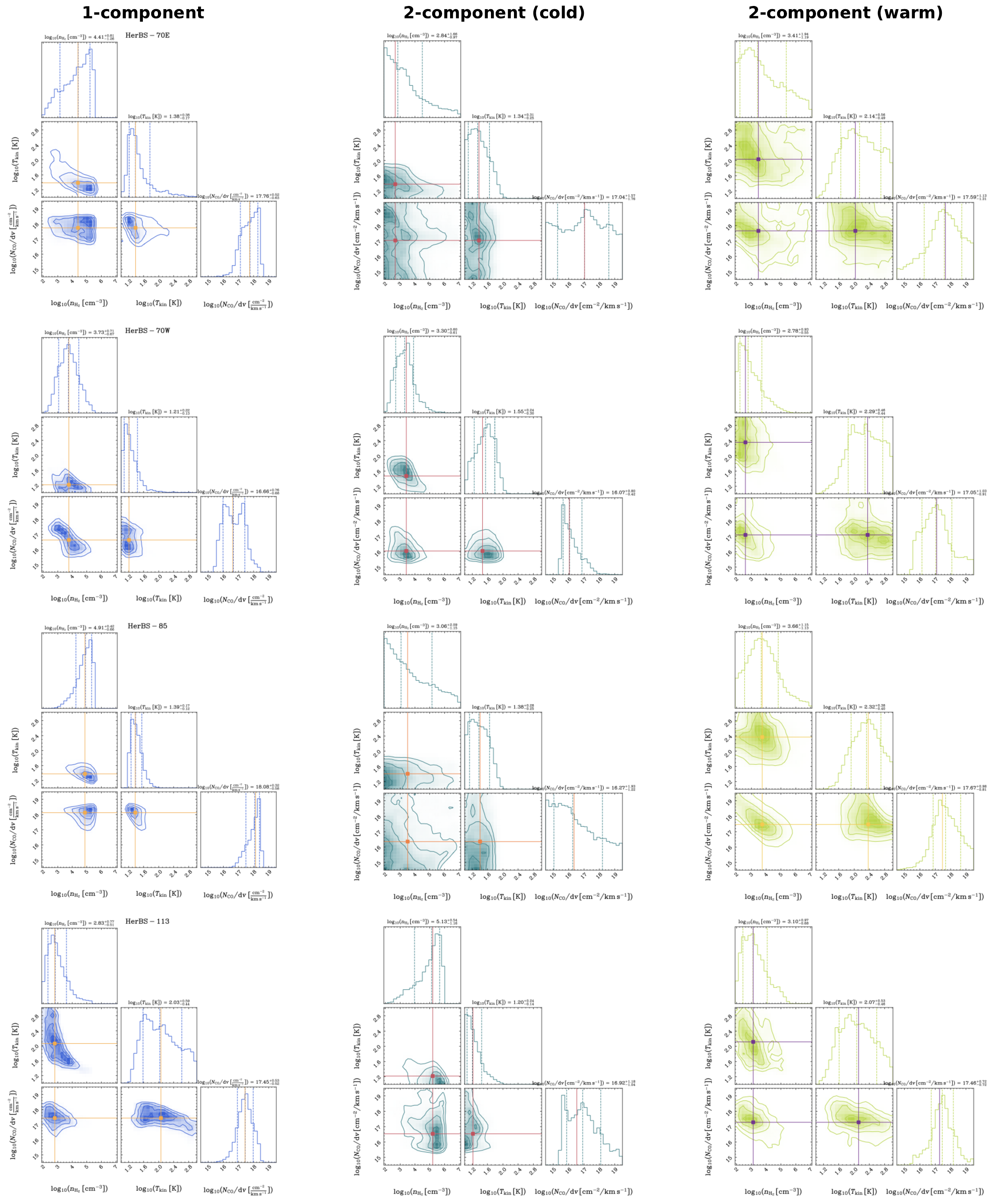}
    \caption{Continued.}
\end{figure*}

\newpage
\section{Impact of the CO(6--5) transition on the LVG modeling of HerBS-43b}\label{app:herbs-43b}
We investigate the impact of including the CO(6--5) transition on the LVG modeling of HerBS-43b. This transition was measured in \citet{neri2020} with a line flux is $4.8 \pm 0.9 \, \rm Jy \, km \, s^{-1}$, however the on-source time was relatively short $t_{\rm obs} \sim 4\, \rm min$, making its value uncertain. We performed an additional fit including the CO(6--5) measurement while adopting the same modeling approach and priors as described in Sect. \ref{sec:sleds}. 

\begin{figure*}[h!]
    \centering
    \includegraphics[width=\linewidth]{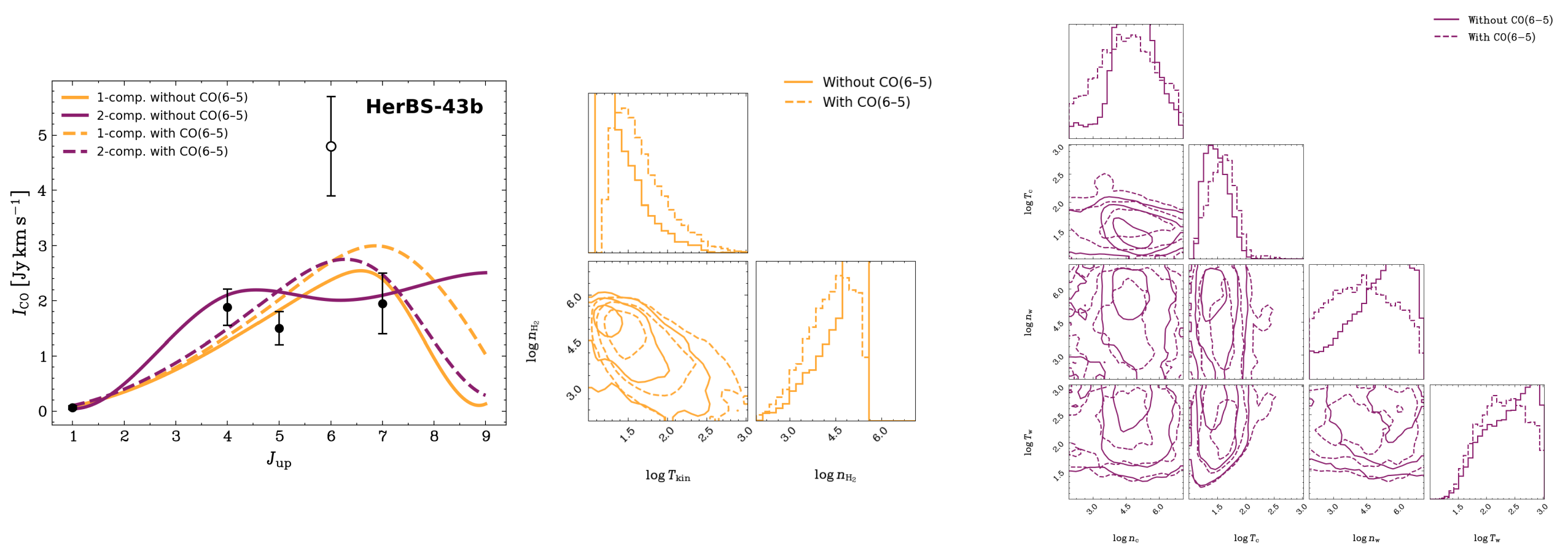}
    \caption{Comparison of the LVG modeling results for HerBS-43b with and without the inclusion of the CO(6--5) transition. Left: CO SLEDs derive from the 1-component (orange) and 2-component (purple) models, with solid and dashed lines corresponding to the fits excluding and including the CO(6--5) transition, respectively. Filled black circles represent the observed CO line fluxes, while the open circle designate the CO(6--5) measurement. Middle and right: posterior probability distributions of the molecular gas density and kinetic temperature derived from the 1-component and 2-component models, respectively. The color and line styles follow those of the CO SLEDs. }
    \label{fig:HerBS-43b-co65}
\end{figure*}

Figure~\ref{fig:HerBS-43b-co65} presents a comparison of the resulting CO SLEDs obtained with and without the inclusion of this transition for both 1- and 2-component LVG models. The measured CO(6--5) transition is substantially larger than those of the adjacent CO(5--4) and CO(7--6) transitions, where neither models are able to reproduce its measured flux within the framework of the adopted LVG assumptions. Despite this discrepancy, the posterior distributions of the gas density and kinetic temperature remain broadly consistent for the 1-component model, whereas more pronounced differences are apparent for the warm component of the 2-component model. Given the short integration time of the CO(6--5) observation, the reliability of this measurement remains uncertain, which we exclude from the current study.

\end{appendix}
\end{document}